\documentclass[10pt,twocolumn,letterpaper]{article}

\usepackage[pagenumbers]{cvpr} 

\definecolor{cvprblue}{rgb}{0.21,0.49,0.74}
\usepackage[pagebackref,breaklinks,colorlinks,allcolors=cvprblue]{hyperref}

\newcommand{\subpara}[1]{\vspace{0.4em}\noindent\textbf{#1.}\hspace{0mm}}
\newcommand{\subparanodot}[1]{\vspace{0.4em}\noindent\textbf{#1}\hspace{0mm}}
\newcommand{\method}{Segmento\xspace}
\newcommand{\methodabbrv}{Segmento\xspace}

\newcommand*{\R}{\mathbb{R}}
\newcommand{\firstone}[1]{\colorbox{red!15}{#1}}
\newcommand{\secondone}[1]{\colorbox{blue!15}{#1}}

\usepackage{url}
\usepackage{xcolor}
\usepackage{amssymb}
\usepackage{xspace}
\usepackage{colortbl}
\usepackage{graphicx}
\usepackage{caption} 
\usepackage{booktabs}
\usepackage{multirow}
\usepackage{longtable}
\usepackage{array}
\usepackage{multirow}

\makeatletter
\newif\ifcvpr@inappendix
\cvpr@inappendixfalse

\newcommand{\CVPRAppendixTOCMarker}{}

\newcommand{\MarkAppendixInTOC}{%
  \addtocontents{toc}{\protect\CVPRAppendixTOCMarker}%
}

\def\cvpr@tocnumberline#1{%
  \hb@xt@\@tempdima{#1.\hfil}%
  \@ifnextchar\hskip\cvpr@eatcvprdot\relax}
\def\cvpr@eatcvprdot\hskip -1em.~{}

\newcommand{\AppendixOnlyTOC}{%
  \begingroup
    \let\numberline\cvpr@tocnumberline
    \let\cvpr@orig@section\l@section
    \let\cvpr@orig@subsection\l@subsection
    \let\cvpr@orig@subsubsection\l@subsubsection
    \let\cvpr@orig@paragraph\l@paragraph
    \let\cvpr@orig@subparagraph\l@subparagraph
    \renewcommand{\l@section}[2]{\ifcvpr@inappendix \cvpr@orig@section{##1}{##2}\fi}
    \renewcommand{\l@subsection}[2]{\ifcvpr@inappendix \cvpr@orig@subsection{##1}{##2}\fi}
    \renewcommand{\l@subsubsection}[2]{\ifcvpr@inappendix \cvpr@orig@subsubsection{##1}{##2}\fi}
    \renewcommand{\l@paragraph}[2]{\ifcvpr@inappendix \cvpr@orig@paragraph{##1}{##2}\fi}
    \renewcommand{\l@subparagraph}[2]{\ifcvpr@inappendix \cvpr@orig@subparagraph{##1}{##2}\fi}
    \renewcommand{\CVPRAppendixTOCMarker}{\global\cvpr@inappendixtrue}
    \tableofcontents
  \endgroup
}
\makeatother

\def\confName{CVPR}
\def\confYear{2027}

\title{\textbf{Segmento}: Flexible In-Context Segmentation of 3D Biomedical Imaging Datasets}

\author{
Hallee E. Wong$^{1,2}$,\
Etienne Chollet$^{2}$,\
Neel Dey$^{2}$,\
Andrew Hoopes$^{1,2}$,\ 
John Guttag$^{1}$,\
Adrian V. Dalca$^{1,2}$ 
\\[0.5em]
{\small $^{1}$MIT Computer Science and Artificial Intelligence Laboratory \qquad $^{2}$Massachusetts General Hospital, Harvard Medical School} \\
{\tt\small hallee@csail.mit.edu, adalca@mit.edu}
\\[0.5em]
}

\begin{document}
\maketitle
\begin{abstract}
Biomedical scientists routinely image organisms, structures, and pathologies that are not represented in existing datasets or encountered during the training of segmentation foundation models. Consequently, these models often perform poorly on such data and require adaptation. While annotating a handful of volumes for fine-tuning is often feasible, retraining itself demands substantial compute and, crucially, machine learning expertise that most biomedical scientists lack. We present Segmento, a system that segments multiple labels in new 3D biomedical datasets given only a few annotated examples, without requiring task-specific training. Segmento uses cross-attention to compare voxel-wise representations of a target volume with those of annotated context regions, reusing features across labels in a single pass. To generalize to new imaging datasets, we train on a broad aggregation of volumetric biomedical datasets and develop a data engine that synthesizes new segmentation tasks. Segmento generalizes across organisms, imaging modalities, anatomical structures, and abnormalities, substantially outperforming existing methods on unseen datasets and accelerating labeling workflows. Code and pre-trained weights are available at \href{https://segmento.csail.mit.edu}{https://segmento.csail.mit.edu}.
\end{abstract}

\begin{figure}[t]
    \centering
    \includegraphics[width=\linewidth]{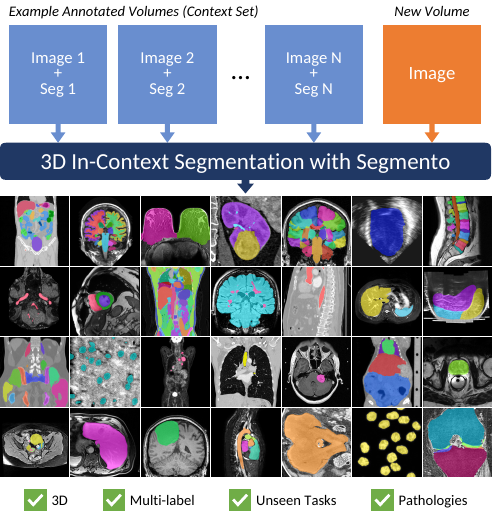}
    \caption{\textbf{\method is a 3D multi-label training-free segmentation tool that is broadly applicable to diverse biomedical image segmentation tasks.} Given a \emph{context} set of annotated examples (either with dense masks or scribbles), \method performs multi-label segmentation on new images. \method is flexible to variable context set sizes and numbers of labels.
    }
    \label{fig:teaser}
\end{figure}

\section{Introduction}

Novel biomedical research routinely generates imaging datasets with cohorts, protocols, and targets of interest that fall outside the training distributions of existing segmentation models. These models therefore underperform on the very images practitioners most need to analyze. Consequently, practitioners still often manually annotate their images to adapt pretrained networks or train ones from scratch. However, this requires dedicated computing infrastructure and machine learning expertise that are generally missing in biomedical settings, substantially slowing the studies the data was acquired for.

As a result, prior work has sought to reduce the need for training by reducing labeling effort. Interactive segmentation methods~\cite{SAM,wong2024scribbleprompt,isensee2025nninteractive,ma2025medsam2} predict masks from user-provided clicks, scribbles, and bounding boxes, making each volume faster to label. However, users still annotate each new volume from scratch, one structure at a time, which is slow for multi-label 3D datasets with dozens to thousands of samples. For dataset-level annotation, human-in-the-loop frameworks repeatedly train a network on the volumes annotated so far and use its predictions to pre-annotate the rest~\cite{wasserthal2023totalsegmentator, xu2026cads}, often adding active learning to choose which volume to annotate next~\cite{diaz2024monailabel}. However, as these approaches iteratively retrain networks, they still require training expertise and computational infrastructure.

Given a few annotated examples (a \emph{context set}), in-context segmentation methods segment new target images without retraining~\cite{bar2022visual, wang2023seggpt, universeg}. However, current methods are impractical for volumetric data: many are 2D only, and most 3D methods are designed for binary targets and must be rerun for every label of interest~\cite{hu2025medverse, li2026unimedseg}. 
A few 3D methods reuse image features across labels, but they compress information about each label and underperform with large and diverse context sets~\cite{gao2025show, gao2026learning}. 

Methods that pair in-context and interactive segmentation to annotate entire datasets are similarly limited to 2D slices and one label at a time~\cite{wong2025multiverseg, wu2024one}. Further, most combine target and context volumes through spatially local operations~\cite{universeg}, implicitly assuming spatial correspondence across scans. Non-local targets (e.g., lesions) break this assumption and are segmented poorly. Lastly, these methods typically require densely annotated context examples, precisely the annotations practitioners hope to minimize. 

\subpara{Contributions} We present Segmento~(\cref{fig:teaser}), a multi-label in-context segmentation system that segments new 3D biomedical datasets without training or fine-tuning (hence \textit{training-free} for new tasks). Segmento takes a representation-based approach: a shared encoder extracts per-voxel representations from the target and all context volumes, and a cross-attention head compares every target voxel against the representations of each annotated label in the context volumes. This non-local comparison accommodates any number of context examples and annotated voxels, removes the need for spatial alignment between volumes, and avoids large GPU memory requirements at inference. Because features are shared across labels, Segmento can also be trained jointly on dozens of labels at once. For robust generalization, we train on the broadest aggregation of volumetric segmentation datasets to date. We further develop a data engine for in-context segmentation that synthesizes new multi-label in-context tasks with consistent shapes, layouts, and appearances within each task, improving performance on unseen datasets.

Out of the box, Segmento outperforms existing in-context methods on datasets and biomedical applications not seen in training. Segmento also accelerates dataset-level annotation. For example, instead of densely annotating the context examples, users can sparsely scribble on them without significant loss in accuracy. Segmento can also warm-start interactive segmentation tools, jointly reaching the accuracy of fully supervised networks trained on the same examples with fewer user corrections than interactive segmentation alone. 
These capabilities let practitioners segment entire studies from a few roughly annotated examples, without training or tuning a network themselves.

\begin{figure*}[t]
    \centering
    \includegraphics[width=\linewidth]{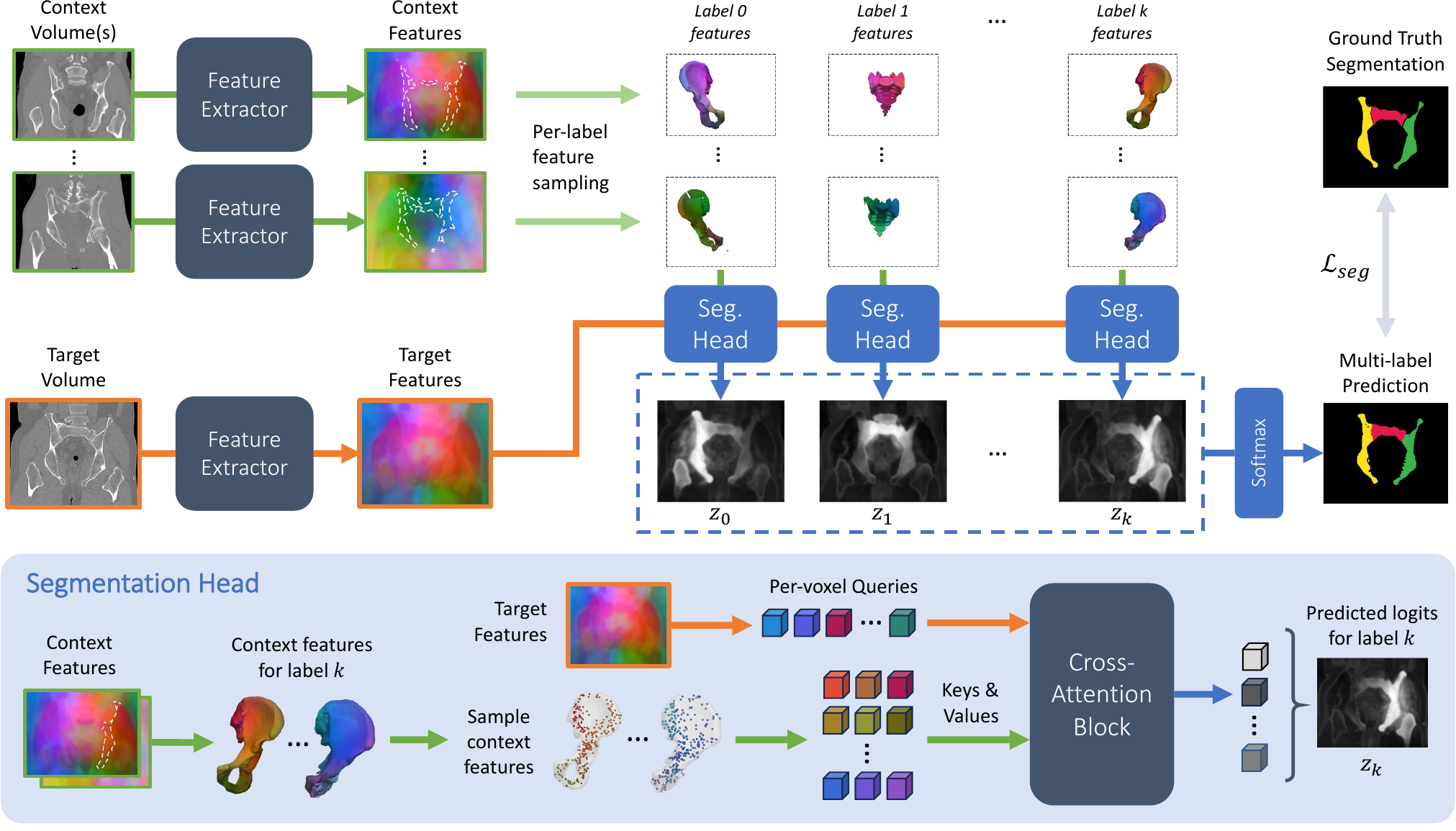}
    \caption{\textbf{\method overview.} 
    \textbf{First}, the feature extractor is used to generate spatial features for the target volume and each of the context volumes.  
    \textbf{Second}, a segmentation head predicts logits per label for each voxel in the target volume using the target features and randomly sampled context features. 
    The transformer block performs cross-attention between a query target feature and the sampled context features; all target features are processed in parallel. 
    \textbf{Lastly}, we apply a softmax across the $K$ predicted logits to produce normalized predictions. 
    }
    \label{fig:training_overview}
\end{figure*}

\section{Related Work}

\subpara{Training-based adaptation}
A common approach to segmenting a new dataset is to manually annotate a subset, then train a task-specific model. AutoML pipelines reduce the expertise required but still necessitate dedicated compute and hours to days of training~\cite{isensee_nnunet_2021, diaz2024monailabel}. Fine-tuning models pretrained on large-scale real~\cite{zhou2021modelgenesis, tang2022self} or synthetic data~\cite{dey2025anatomix, gao2026learning} can reduce the training burden. Meta-learning approaches can further simplify adaptation by representing each task with an embedding, requiring only a new embedding to be learned for each task~\cite{gao2024training, ye2023uniseg, zhang2021dodnet}. Unlike these approaches, \method performs new segmentation tasks \emph{without} task-specific training.  

\subpara{In-context segmentation}
In-context segmentation methods perform new segmentation tasks from a few annotated input examples, without task-specific training. Related \emph{few-shot} methods similarly use limited examples but may require fine-tuning.

Early natural vision approaches framed in-context learning as generative in-painting~\cite{wang2023seggpt, bar2022visual}. Recent frameworks use pre-trained foundation models to match features between the target and context examples~\cite{samuel2024dpm, zhang2024persam, liu2023matcher, cuttano2026insid3, espinosa2025notime}. 
Some perform feature matching directly, without additional training~\cite{cuttano2026insid3, samuel2024dpm}, while others use the matches to generate pseudo-prompts for use by interactive segmentation models~\cite{zhang2024persam, liu2023matcher, zhang2024bridge}. More elaborate matching functions have been designed using transformer-based decoders~\cite{meng2024segic, liu2024sine, zhu2024unleashing} or dense pixel-level cross-attention~\cite{shi2022dense, min2021hsnet}, with most focusing on 2D binary segmentation of natural images. \method similarly builds on pretrained features, but uses an expressive cross-attention head mixing sampled context and target features to perform multi-label segmentation of 3D biomedical volumes.

In medical imaging, 2D in-context segmentation methods have instead relied on training with dense feature fusion~\cite{universeg, rakic2024tyche, czolbe2023cvpr, wong2025multiverseg}.
More recent methods extend in-context segmentation to 3D medical images ~\cite{hu2025medverse, hu2025neuroverse3d, li2026unimedseg, gao2025show}. None are designed for multi-label segmentation, and some are tailored to a specific anatomy, such as brains~\cite{hu2025neuroverse3d}. A recent medical imaging framework explored in-context segmentation with synthetic labels as a pretraining objective for 3D representation learning, but the resulting representations struggle with pathology targets that vary in location and extent across scans~\cite{gao2026learning}. \method supports accurate multi-label segmentation across diverse biomedical datasets.  

\subpara{Learning from sparse annotations}
Interactive segmentation tools generate segmentations from sparse annotations such as clicks, scribbles, and bounding boxes~\cite{SAM, wong2024scribbleprompt, ma2024segment, isensee2025nninteractive}, but require user input for every image. Sparse in-context tools instead only require annotations on a few context examples to segment the rest of the dataset~\cite{wu2024one, hu2025weakicl, LabelAnything, li2026unimedseg}. Sparsely-supervised methods similarly learn from sparse annotations but require task-specific training~\cite{gotkowski2025revisiting, han2024dmsps, zhang2022cyclemix, lin2016scribblesup}. In contrast, \method can perform in-context segmentation with varying granularity of context masks ranging from random points and scribbles to dense masks, enabling trade-offs between annotation effort,  inference time, and accuracy.

\begin{figure*}[t]
    \centering
    \begin{subfigure}{\linewidth}
        \centering
        \includegraphics[width=\linewidth]{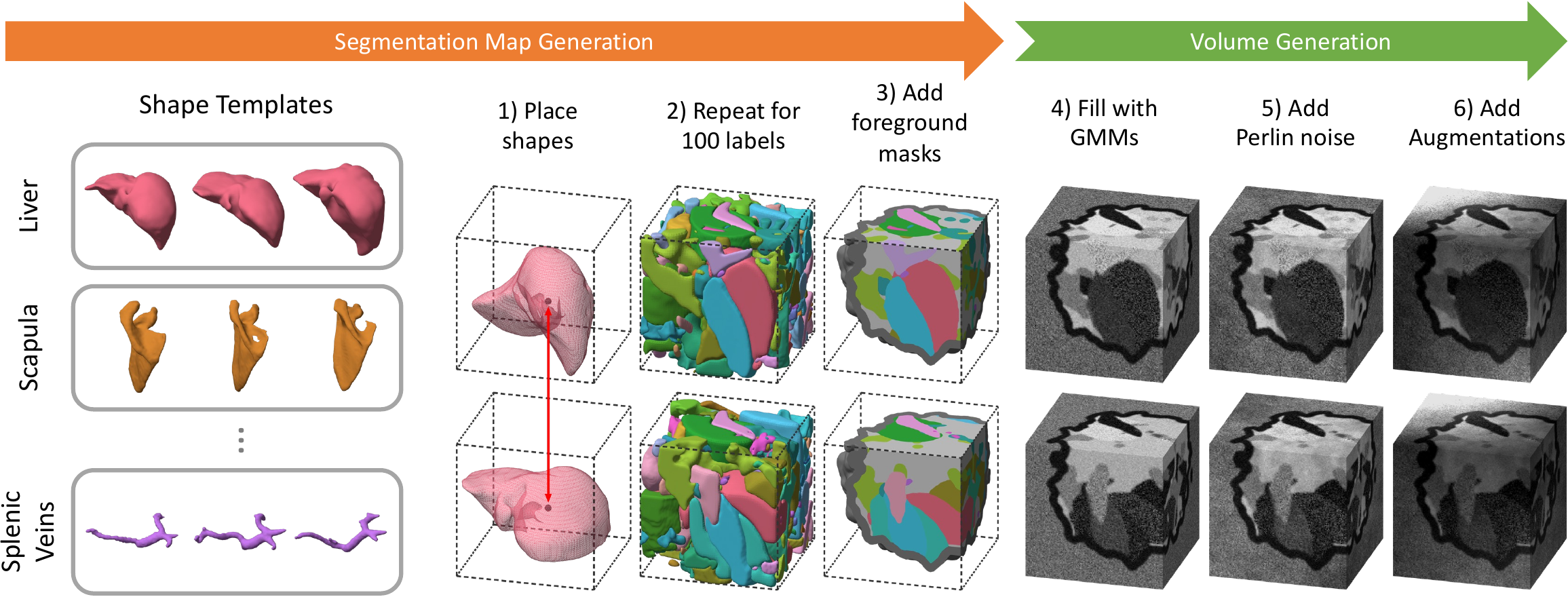}
        \caption{\textbf{Synthetic data generation process.}  }
        \label{fig:synth_pipeline}
    \end{subfigure}
    ~
    \begin{subfigure}{\linewidth}
        \centering
        \includegraphics[width=\linewidth]{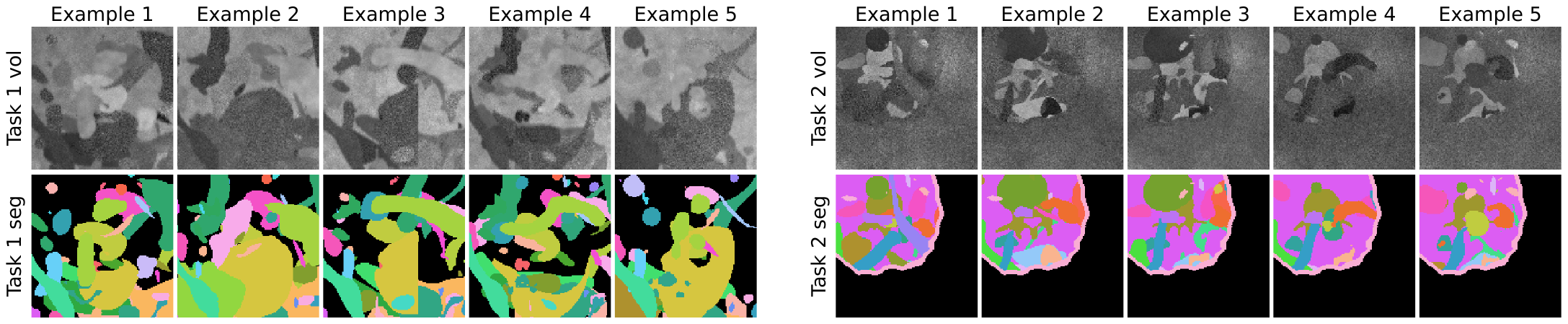}
        \caption{\textbf{Synthetic data examples.}}
        \label{fig:synth_examples}
    \end{subfigure}
    \caption{
    \textbf{Synthetic data for in-context learning.} 
    Each synthetic label is created by sampling and placing shape templates of one real class (e.g., liver) at the same random location in every label map of a task. The maps are then assigned intensities from a Gaussian mixture model with task-shared per-class parameters, followed by intensity augmentations.
    } 
    \vspace{-0.3\baselineskip}
\end{figure*}

\section{\method}

\cref{fig:training_overview} illustrates our approach. 
Segmento consists of an image encoder $f_\theta$ that extracts voxel-wise spatial features and a shared segmentation head $g_\phi$ that uses target and context features to segment the target image.
For a new segmentation task with $K$ label classes, we aim to segment a target volume $x$ into a multi-label segmentation mask $y \in \{0,1,...,K-1\}$.
Let $J$ be a set of $n_c$ labeled context voxels from a set of context volumes $\{ x^\tau_i \}_{i=1}^N$ and segmentation maps $\{ y^\tau_i \}_{i=1}^N$ from the same task~$\tau$. 
 
\method uses a shared convolutional encoder to extract spatial features independently from the target and each context volume. A segmentation head uses cross-attention to integrate these features and predict class scores from each target voxel. A softmax across the classes produces the multi-label segmentation predictions $\{\hat{y}_k\}_{k=0}^{K-1}$.

\subpara{Architecture} 
The encoder $f_\theta$ maps the volume $x \in [0,1]^{h \times w \times d}$ 
to features $u \in \mathbb{R}^{(h \times w \times d) \times b}$ 
with dimension $b$ for every voxel, and is implemented as a U-Net. 
For each label, the segmentation head performs cross-attention using $n_t$ target voxel features $u \in \R^{n_{t} \times b}$ as queries and $n_c$ context voxel features $v \in \R^{n_{c} \times b}$ as keys and values.

To predict label $k$ at voxel $i$, we project the target features and context features sampled from class $k$ to embedding dimension $e$, followed by layer normalization (LN): $\bar u^{(i)} = u^{(i)} W_E$, $\tilde u^{(i)} = \mathrm{LN}_{\mathrm{q}}(\bar u^{(i)})$, and $\tilde v_k = \mathrm{LN}_{\mathrm{kv}}(v_k W_E)$,
where $W_E \in \R^{b \times e}$ is a weight matrix. 
The transformer block then performs cross-attention using target embeddings $\tilde u$ as the query and the context embeddings $\tilde v_k$ as keys and values, 
$r_k = \bar u^{(i)} + \mathrm{MHA}(\tilde u^{(i)}, \tilde v_k, \tilde v_k)$ and $z_k = \mathrm{LN}_{\mathrm{o}}(r_k + \mathrm{FFN}(\mathrm{LN}_{\mathrm{f}}(r_k)))\, w$, 
where $\mathrm{MHA}(\cdot)$ denotes multi-head attention, $\mathrm{FFN}(\cdot)$ is a feed-forward network, and $w \in \R^{e}$ projects the output to a scalar label score. We apply a softmax across $K$ label scores at each target voxel $i$ to obtain normalized predictions $\{\hat{y}_k^{(i)}\}_{k=0}^{K-1}$. The segmentation head processes all target voxels in parallel.

\subpara{Loss}
\method's per-voxel prediction approach enables computationally efficient training with sparse label supervision. 
During training, we randomly sample $n_t$ voxels from the target volume, make predictions, and compute the loss $\mathcal{L}_{\theta,\phi}(\hat{y}, y) = \sum_{k=0}^{K-1} \ \mathcal{L}_{seg}\left(\hat{y}^k_{j \in J_t}, \ y^k_{j \in J_t}\right)$,
where $J_t$ is the set of voxels randomly sampled from the target volume and $\mathcal{L}_{seg}$ is a hybrid Dice and cross-entropy loss with equal weights. 

\subpara{Training} 
In training, we predict labels for a subset of target voxels $J_t$, reducing the VRAM needed for each target and enabling training on over a hundred labels jointly. 
We train on $K \cdot 1024$ randomly sampled target voxels per example, where $K$ is the number of labels. In practice, we sample a minimum of 5 target voxels per label in the target volume, and the remaining voxels are sampled uniformly. 

In training, given a target volume, we randomly sample $N = 4$ context examples from the remaining examples in the task. For each context set, we randomly sample a total of $n_c=2048$ voxels per label class, divided evenly among the context examples containing the label. Labels in the target volume that do not appear in any of the context entries are dropped from the loss. We initialize $f_{\theta}$ with weights from anatomix, a 3D network pre-trained on diverse synthetic volumes to learn robust anatomical features~\cite{dey2025anatomix}. More details are provided in \cref{appendix:experimental_setup}. 

\section{Data}

\subsection{Real training data}
\method is trained on a collection of over 126,000 real 3D biomedical image examples from 159 datasets and 19,000 synthetically generated examples. 
The collection spans a wide variety of imaging modalities, including MRI, CT, PET, ultrasound, and microscopy, and it covers diverse pathology and anatomy, including brain, head, neck, spine, thorax, abdomen, pelvis, bones, muscles, cells, vessels, and lesions. We sample 80\% of training batches from real data and 20\% from synthetic data. Training dataset curation details are in \cref{appendix:data}.

\subpara{Task definition}
We define a multi-label segmentation task as a unique combination of dataset, sub-dataset, modality, acquisition protocol, and multi-label segmentation map. During training and evaluation, we sample the target and context examples from the same task. Details of how overlapping subjects across datasets, multi-annotations per image, and/or datasets with non-exclusive label ontologies were handled are in \cref{appendix:data_processing}.

\subpara{Augmentation}
We perform \emph{task} augmentation to increase the diversity of training tasks~\cite{universeg}. In task augmentation, we apply the same random augmentation to the target and context examples to transform all examples consistently. We detail the augmentations in \cref{appendix:augs}.

\subsection{Synthetic training data}
To further augment our training, we also generate synthetic data (\cref{fig:synth_examples}). \cref{fig:synth_pipeline} illustrates the process. 
Generating synthetic segmentation \emph{tasks} for in-context segmentation requires synthesizing sets of semantically consistent synthetic images and label maps. Following~\cite{dey2025anatomix}, we create synthetic label maps by placing labels sampled from real scans (e.g., a liver) at random locations in an empty voxel grid until it contains the desired number of labels. Intensity volumes are then sampled from these label maps.

\subpara{Simulating label maps}
For in-context segmentation, each task needs $N$ label maps in which every synthetic class has a consistent meaning. We therefore generate the label maps of a task jointly. For each synthetic class $k$, we choose one real label class and draw $N$ instances of it from different scans, one per label map. For example, synthetic class $1$ might be $N$ livers and class $2$ might be $N$ hearts. To make tasks spatially consistent, we place the centroids of all $N$ instances of class $k$ at the same random position. The resulting label maps share similar shapes and locations for each class across the task.
As in \cite{dey2025anatomix}, we also simulate foreground-background masking in 2/3 of the tasks and encase half of the masked volumes with a layer-like label map of random width to emulate layers commonly seen in biomedical volumes such as cell membranes or fat. 

\subpara{Synthetic volumes}
Given a set of $N$ related synthetic label maps containing $K$ label classes, we populate each volume using a $K$-component Gaussian Mixture Model (GMM) with parameters $\{\mu_k, \sigma_k\}_{k=0}^{K-1}$. To create semantic consistency across labels with some variation, we use different parameters $\{\mu_k, \sigma_k\}_{k=0}^{K-1}$ for each volume $i$, 
$\mu_k^i := \bar{\mu}_k + \epsilon_{k,1}^i$ and
$\sigma_k^i = \bar\sigma_k \exp(\epsilon^i_{k,2})$
where $\bar{\mu}_k, \bar{\sigma}_k$ are sampled once per label $k$ per task and $\epsilon_{k,1}, \epsilon_{k,2}$ are sampled per volume $i$ and per label $k$ to create subtle variation across volumes within each task.
We then multiply every volume in the task with multi-scale Brownian noise~\cite{perlin1985image} to add texture. We also apply a random bias field and gamma augmentation to the entire task to increase appearance variability. Low-level generation details are in \cref{appendix:synth_data}.

\begin{figure}[t]
    \centering
    \includegraphics[width=\linewidth]{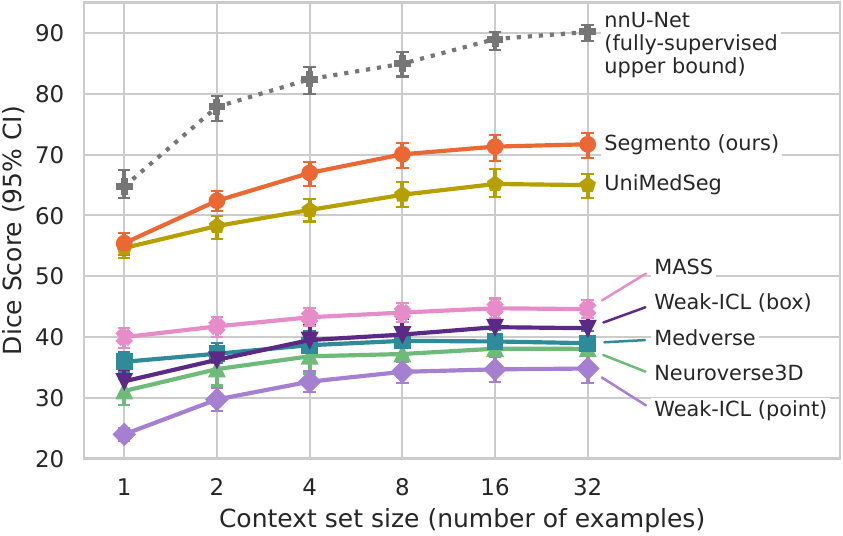}
    \caption{
    \textbf{\method produces higher Dice predictions than the in-context segmentation baselines} on average across 13 datasets unseen during training. We evaluate \method using the best number of context points per label selected for each context size using the validation data.
    \vspace{-0.2\baselineskip}
    }
    \label{fig:main_icl_results_by_cs}
\end{figure}

\section{Experiments}

We conduct experiments to benchmark \method against baselines, demonstrate how it can be used by practitioners to segment new datasets, and analyze design decisions. 


\subpara{Evaluation data}
We evaluate on 13 datasets covering segmentation tasks unseen during training that capture a range of generalization capabilities. 
These data include segmentation tasks on unseen organisms~\cite{MouseOrgans,InsectAnatomy,roos2026cochleanet}, unseen pathology and surgical devices~\cite{EPISURG,NCBI_Imaging_Data_Commons_adrenal_acc_ki67_seg_1, NCBI_Imaging_Data_Commons_adrenal_acc_ki67_seg_2,Pengwin,TotalSegmentator_hip_implant}, unseen thin structures~\cite{SKM_TEA,OAIZIB_original,OAIZIB_CM,zhang2025tom500}, and other unseen combinations of segmentation targets and image types~\cite{NasalSeg, UT_EndoMRI_1, UT_EndoMRI_2, bonehub_feet_1, bonehub_feet_2}. 
We use the validation split of 10 datasets to select the best inference approach for each method, and report results on the test split of 13 evaluation datasets. 

\subpara{Baselines}
We compare to five in-context 3D medical image segmentation methods (UniMedSeg~\cite{li2026unimedseg}, MASS~\cite{gao2026learning}, Medverse~\cite{hu2025medverse}, Neuroverse3D~\cite{hu2025neuroverse3d}), including a sparse in-context method, Weak-ICL~\cite{hu2025weakicl}. 
For each method, we resample the data to the method's training resolution for inference, then return the predictions to native resolution for evaluation. We use the official weights for each model, and provide more baseline details in \cref{appendix:baselines}.
To establish dataset-specific upper bounds, we train multiple \textit{fully-supervised} nnU-Net~\cite{isensee_nnunet_2021} models on each multi-label evaluation segmentation task, using different-sized subsets of the respective evaluation data. 
%

\subsection{In-context segmentation performance}

\begin{figure*}
    \centering
    \begin{subfigure}{\linewidth}
        \centering
        \includegraphics[width=\linewidth]{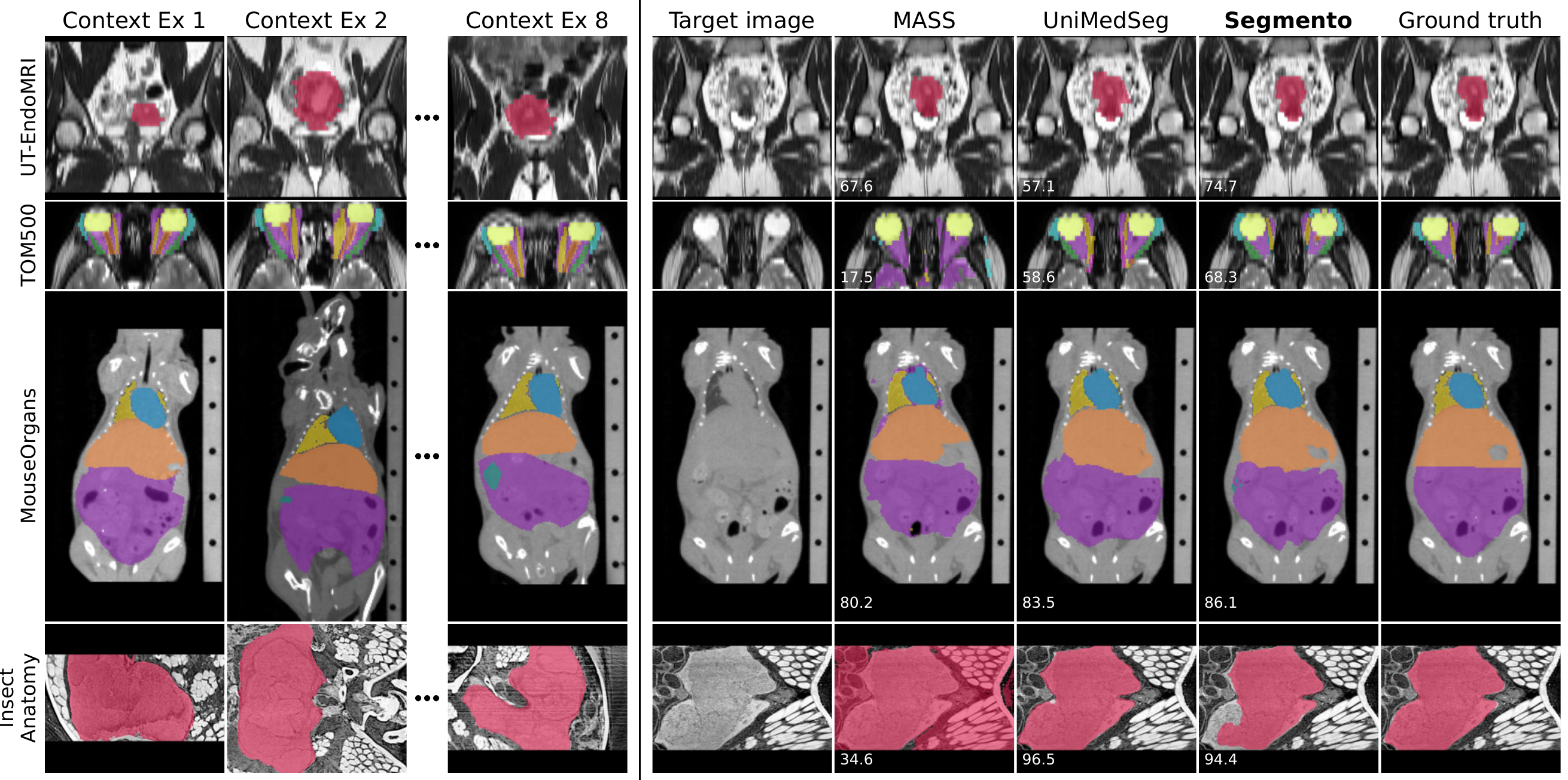}
        \caption{
        \textbf{Multi-label segmentation on unseen species and anatomy.}
        \emph{Rows}: 
        (1) uterus segmentation in T2 MRI of patients with endometriosis~\cite{UT_EndoMRI_1, UT_EndoMRI_2}. 
        (2) orbital structures on T2 MRI~\cite{zhang2025tom500}. 
        (3) mouse organ segmentation on $\mu$CT~\cite{MouseOrgans}.
        (4) ant brain segmentation on $\mu$CT~\cite{InsectAnatomy}.
        }
        \label{fig:example_predictions_multi-label}
    \end{subfigure}
    \begin{subfigure}{\linewidth}
        \centering
        \includegraphics[width=\linewidth]{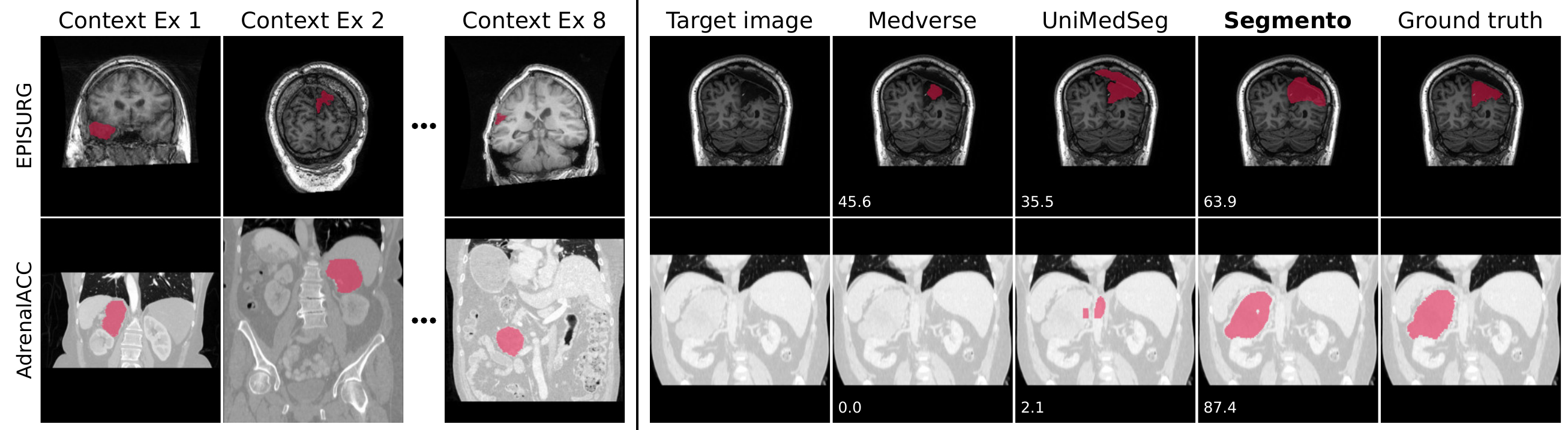}
        \caption{
        \textbf{Pathology segmentation.}
        \emph{Top}: resection cavity segmentation on T1-MRI~\cite{EPISURG}.
        \emph{Bottom}: adrenal tumor segmentation on CT~\cite{NCBI_Imaging_Data_Commons_adrenal_acc_ki67_seg_1, NCBI_Imaging_Data_Commons_adrenal_acc_ki67_seg_2}.
        }
        \label{fig:example_predictions_pathology}
    \end{subfigure}
    \caption{
    \textbf{\method segments pathology whose location and size vary across scans, and performs new multi-label tasks on unseen anatomy.}
    We show results on representative test examples with a context size of 8 using all context points for inference. We show more examples in \cref{appendix:experiments}.
    }
    \label{fig:example_predictions}
\end{figure*}

\cref{fig:main_icl_results_by_cs} shows that \method matches or outperforms the baselines, on average, at all context set sizes across evaluation datasets unseen during training. UniMedSeg is the most competitive in-context baseline. The performance of all methods improves with increasing context size. \cref{fig:example_predictions} shows example predictions, demonstrating that \method can segment new multi-label maps (\cref{fig:example_predictions_multi-label}), and segment pathology even when the location and size vary across scans (\cref{fig:example_predictions_pathology}). 

\method reaches performance similar to fully-supervised models for small training set sizes on 6 datasets. In \cref{sec:interactive_in_context}, we demonstrate that \method's predictions can be efficiently corrected with interactions to match or surpass the performance of fully-supervised models on 10 out of 13 datasets. We show results by dataset in \cref{appendix:experiments}.

\begin{figure}[t]
	\centering
	\includegraphics[width=\linewidth]{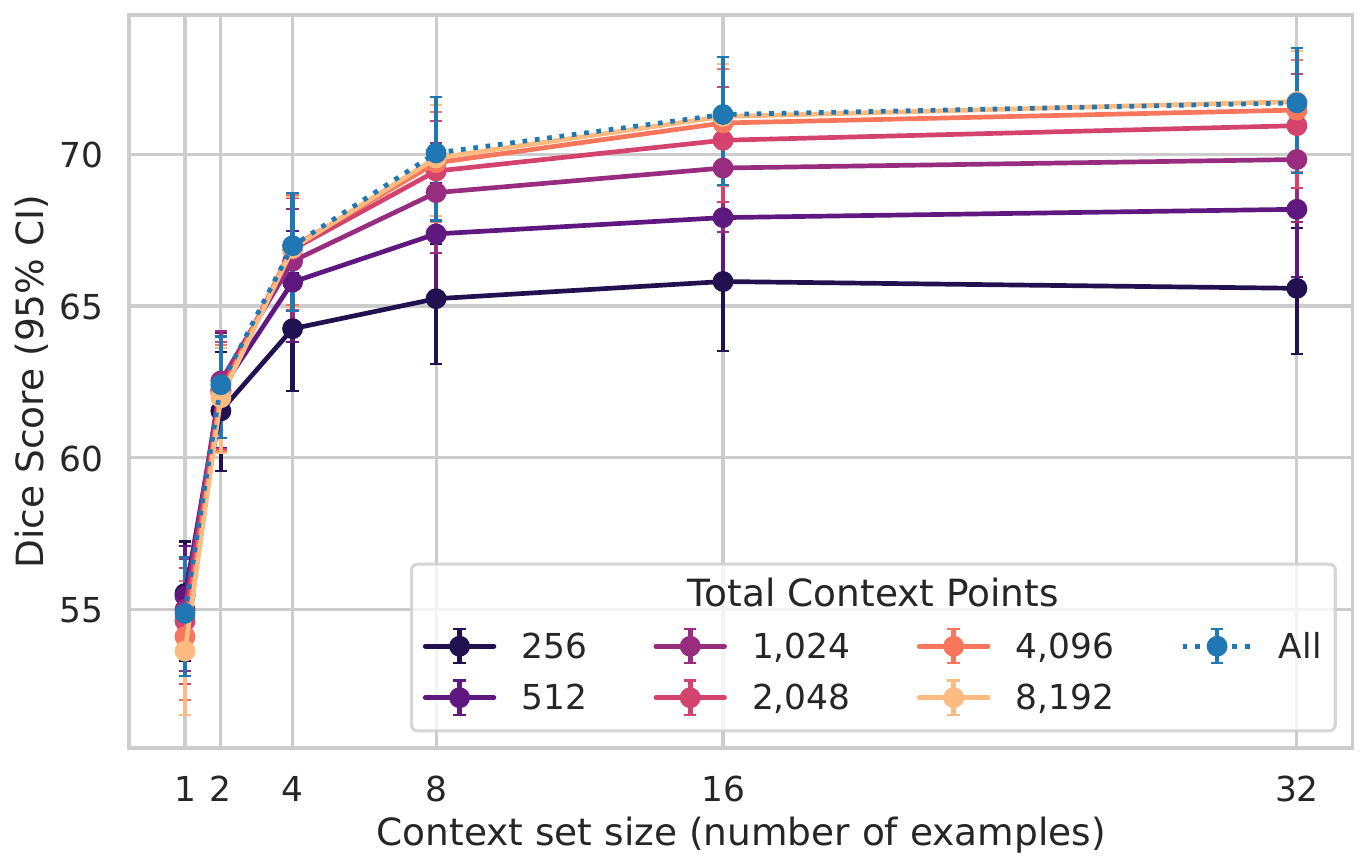}
	\caption{
	\textbf{Analysis of \method: Dice score vs. context size and number of context points}. We vary the number of volumes in the context set (context size) and the total number of context points randomly sampled per class. \method was trained with context sets of size 4 and $2048$ context points per label class.
    }
	\label{fig:context_size_and_points}
\end{figure}

\subsection{Computational efficiency}

\method is not only more accurate than the baselines but also requires less runtime than the next most accurate baseline. Additionally, \method's design enables users to trade off computation and accuracy at inference time, enabling predictions from a variable number of context examples and a variable number of total context points. 

\subpara{Varying the number of context points}
\cref{fig:context_size_and_points} shows the impact of both increasing the context set size and altering the number of sampled points. For smaller context sets, increasing the number of context volumes is more valuable than increasing the number of reference features per context example. As the context size grows, increasing the number of context points has a larger effect on Dice. However, increasing the number of context points has diminishing returns as the context labels saturate. We show results by dataset with similar trends in appendix \cref{fig:analysis_by_dataset}.

\subpara{Computational efficiency compared to baselines}
\method not only produces the predictions with the highest Dice among in-context methods, but also requires the lowest inference runtime (\cref{tab:inference_runtime}) when run with 1,024 context points per label. It is substantially more efficient than both the baseline with the next best Dice (UniMedSeg) and the task-specific nnU-Nets. Increasing the number of context points used by \method improves Dice (\cref{fig:context_size_and_points}), but at the expense of increased inference runtime. \method's memory footprint stays constant for $\leq 8{,}192 $ context points/class because the encoder is applied sequentially and the segmentation head keeps a subset of context features in memory to make predictions.

\begin{table}[t]
    \centering 
    \caption{\textbf{Computational efficiency for multi-label inference} with a context size of 8 on an 80 GB A100. We measure runtime and peak VRAM on 10 random test volumes per task, aggregated across datasets. We evaluate Dice on the full test split. nnU-Net training time (14 hours on average) is excluded. 
    }
    \label{tab:inference_runtime}
    \rowcolors{2}{white}{gray!15}
    \resizebox{\linewidth}{!}{%
    \begin{tabular}{p{3.2cm}cccc}
        \toprule
         Method & Param & VRAM & Runtime (s) & Dice \\
         \midrule
         nnU-Net~\cite{isensee_nnunet_2021} & 30.7--43.5M & 8.1 GiB & $19.97 \pm 27.03$ & $85.4 \pm 1.4$ \\
         \midrule
         Weak-ICL (point)~\cite{hu2025weakicl} & 70.9M & 12.8 GiB & $1.64 \pm 1.50$ & $34.3 \pm 1.0$ \\
         Neuroverse3D~\cite{hu2025neuroverse3d} & 70.9M & 12.7 GiB & $1.46 \pm 1.34$ & $37.2 \pm 1.5$ \\
         Medverse~\cite{hu2025medverse} & 71.1M & 9.1 GiB & $1.76 \pm 1.67$ & $39.4 \pm 1.1$ \\
         Weak-ICL (box)~\cite{hu2025weakicl} & 70.9M & 12.8 GiB & $1.92 \pm 1.68$ & $40.4 \pm 1.4$ \\
         MASS~\cite{gao2026learning} & 120.1M & \textbf{6.5 GiB} & $14.23 \pm 15.48$ & $44.0 \pm 0.8$ \\
         UniMedSeg~\cite{li2026unimedseg} & 29.1M & 7.4 GiB & $6.62 \pm 6.57$ & $63.4 \pm 1.0$ \\
         \midrule
         \textbf{\method (ours)} & & & & \\
         \quad 1,024 points/class & 94.6M & 9.2 GiB & $\mathbf{1.05 \pm 0.30}$ & $68.7 \pm 1.0$ \\
         \quad 2,048 points/class & 94.6M & 9.2 GiB & $1.15 \pm 0.38$ & $69.5 \pm 1.0$ \\
         \quad 4,096 points/class & 94.6M & 9.2 GiB & $1.34 \pm 0.53$ & $69.7 \pm 1.0$ \\
         \quad 8,192 points/class & 94.6M & 9.2 GiB & $1.73 \pm 0.85$ & $69.9 \pm 1.0$ \\
         \quad all points/class & 94.6M & 19.2 GiB & $145.96 \pm 72.78$ & $\mathbf{70.0 \pm 1.1}$ \\
         \bottomrule
    \end{tabular}
    }
\end{table}

\subsection{Reducing annotation requirements}

Unlike most in-context models, \method does \emph{not} require dense annotations for the context volumes, and achieves similar Dice scores with scribble-based context annotations. This dramatically broadens its applicability. 
To demonstrate this, we simulate a practical setting in which annotators scribble on context volumes. We investigate how many voxels must be annotated by scribbles for \method to achieve segmentation performance similar to that obtained with fully annotated context volumes.

\subpara{Setup}
We simulate each scribble as a line between two random points on a random 2D slice that contains the label. For a target of $x$ context points per label, we add scribbles until they cover at least $x$ voxels, then sample $x$ points with replacement from the scribble mask.

\begin{figure}[t]
    \centering
    \begin{subfigure}{\linewidth}
        \centering
        \includegraphics[width=\linewidth]{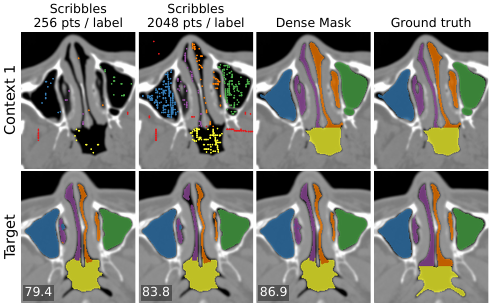}
        \caption{\textbf{Examples of scribbles and predictions} 
        }
        \label{fig:scribble_examples}
    \end{subfigure}
    ~
    \begin{subfigure}{0.95\linewidth}
        \centering
        \includegraphics[width=\linewidth]{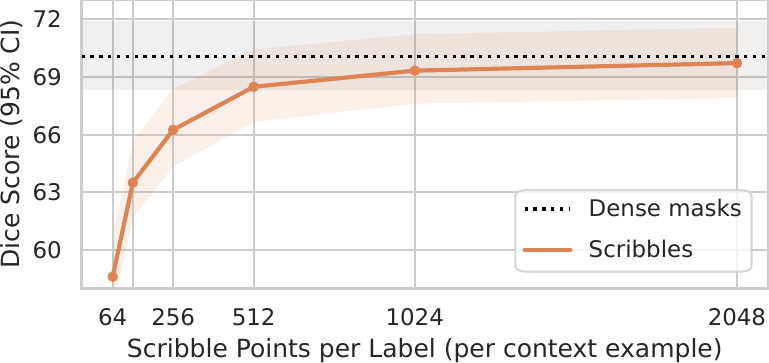}
        \caption{
        \textbf{Dice vs. number of scribble-annotated points}
        }
        \label{fig:scribbles_by_number_points}
    \end{subfigure}
    \caption{\textbf{\method can perform in-context segmentation from scribble annotations.} 
    We evaluate predictions for context size 8 with different numbers of context points sampled randomly from scribbles drawn on the context set. \emph{Dense masks} uses all points from the context set's ground truth masks to make predictions. 
    }
    \label{fig:scribble_results}
\end{figure}

\subpara{Results}
With scribbles covering $\geq$1024 context voxels per label per example (\cref{fig:scribble_results}), for most datasets, the quality of \method's predictions is not significantly different from the predictions with a densely labeled context set ($p$-value $> 0.12$; Wilcoxon signed-rank test). Scribbling on $2048$ voxels per label equates to annotating $45\%$ of foreground label voxels and $0.1\%$ of background voxels on average. These results suggest that dense context annotations can be replaced with scribbles without substantially sacrificing segmentation accuracy.

\subsection{Warm-starting interactive segmentation tools}
\label{sec:interactive_in_context}

While \method outperforms existing in-context segmentation methods, its predictions on some tasks fall short of fully-supervised task-specific models. Interactive segmentation tools can refine imperfect predictions through user corrections. We demonstrate that using \method's predictions to initialize an interactive segmentation tool  (nnInteractive~\cite{isensee2025nninteractive}) reduces the user effort required to achieve accuracy similar to fully-supervised models~\cite{isensee_nnunet_2021}. 

\subpara{Setup}
We compare approaches at an equal number of clicks. For \emph{Segmento$\rightarrow$nnInteractive}, we provide \method's prediction to nnInteractive as input and refine each label separately, with one correction click sampled from the center of the largest component of the error region per round of interaction. We fine-tune nnInteractive on our training data using \method predictions and correction clicks (see \cref{appendix:interactive_in_context}). 
UniMedSeg (the second best method in \cref{fig:main_icl_results_by_cs}) supports only positive clicks, so after its in-context prediction we refine each label with clicks at the center of the false-negative region. The nnInteractive-only baseline segments each label independently, without an initial prediction.

\begin{figure}[t]
    \centering
    \begin{subfigure}{\linewidth}
        \centering
        \includegraphics[width=\linewidth]{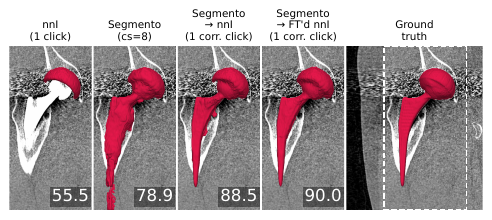}
        \caption{\textbf{\method can reduce prompt ambiguity in interactive segmentation}. With 1 click, the segmentation task is ambiguous, and nnInteractive segments part of the implant. With a warm start from \method, nnInteractive segments the entire implant. We show cropped predictions. 
        }
        \label{fig:hip_implant_example}
    \end{subfigure}
    ~
    \begin{subfigure}{0.98\linewidth}
        \centering
        \includegraphics[width=\linewidth]{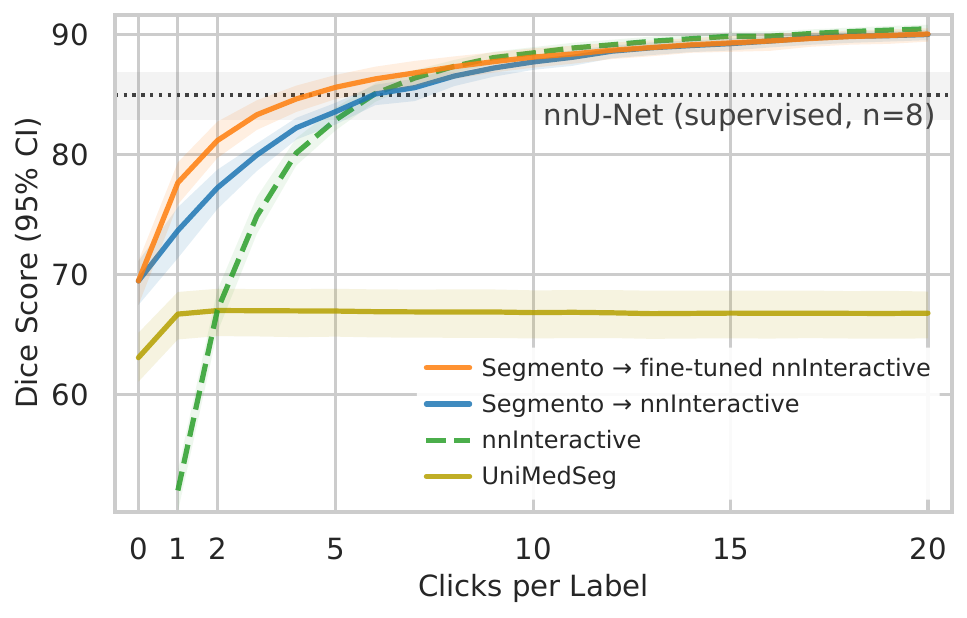}
        \caption{\textbf{Dice scores across all evaluation datasets by number of clicks}}
        \label{fig:dice_vs_clicks}
    \end{subfigure}
    \caption{
    \textbf{Segmento can warm-start interactive segmentation tools.} We show results with context size 8, using 1 correction click in the center of the largest error region component in each round. 
    }
\end{figure}

\subpara{Results}
\cref{fig:dice_vs_clicks} shows that warm-starting nnInteractive with \method reduces the number of corrective clicks needed to surpass fully supervised model performance. The improvement over nnInteractive alone is greatest at low click count (\cref{fig:hip_implant_example}). In contrast, UniMedSeg's performance plateaus after the first correction click. Similar trends hold across context sizes and datasets (see \cref{appendix:interactive_in_context}).

\subsection{Ablations}

We conduct ablations of key \method design decisions using the validation split of 10 datasets (\cref{tab:incontext_training_ablation_dice}). 

\subpara{Multi-label training}
A feature of \method's architecture is the ability to perform multi-label segmentation by sharing volumetric image features across predictions for each label. Multi-label training improves performance on the out-of-domain data ($p < 0.01$; paired bootstrap). 

\subpara{Training context size}
The model trained with a fixed context size of 4 achieves higher Dice at all context sizes $>1$ that we evaluated, compared to the model trained with a variable context size of 1 to 4. 

\begin{table}[t]
    \caption{\textbf{Performance of different training strategies.} 
    We evaluate in-context segmentation performance on 10 validation datasets with a context size of 4 and 2048 total context points per label using Dice score. We show more results on other context sizes and per-dataset with similar trends in \cref{appendix:ablations}.
    }
    \label{tab:incontext_training_ablation_dice}
    \rowcolors{20}{white}{gray!15}
    \centering
    \resizebox{\linewidth}{!}{%
    \begin{tabular}{ccccc|c}
        \toprule
        \begin{tabular}{@{}c@{}}Multi-\\label\end{tabular} & \begin{tabular}{@{}c@{}}Real\\data\end{tabular} & \begin{tabular}{@{}c@{}}Synth.\\data\end{tabular} & \begin{tabular}{@{}c@{}}Embed.\\dim. $e$\end{tabular} & \begin{tabular}{@{}c@{}}Context\\size\end{tabular} & \begin{tabular}{@{}c@{}}In-Context\\Dice\end{tabular} \\
        \midrule
                   & \checkmark & \checkmark & 64  & $4$     & $63.7 \pm 1.1$ \\  
        \checkmark & \checkmark & \checkmark & 64  & $4$     & $65.8 \pm 1.0$ \\  
        \checkmark & \checkmark &            & 128 & $4$     & $65.1 \pm 1.0$ \\  
        \checkmark & \checkmark & \checkmark & 128 & $4$     & $\mathbf{69.9 \pm 1.1}$ \\  
        \checkmark & \checkmark & \checkmark & 128 & $[1,4]$ & $67.8 \pm 1.2$ \\  
        
        \bottomrule
    \end{tabular}
    }
\end{table}

\subpara{Synthetic data}
Synthetic training data significantly improves the mean Dice scores of predictions on out-of-domain data ($p < 0.01$; paired bootstrap). Synthetic data was most helpful on nasal cavity and knee cartilage tasks.

\section{Discussion}

\subpara{Limitations}
Although \method eliminates task-specific training, it still requires users to annotate an initial set of examples. Future work could further reduce this effort by enabling users to annotate multiple volumes jointly. \method also struggles with extremely sparse annotations (e.g., a single scribble), likely because it was trained with 2048 context points per label. We observe lower accuracy on low-contrast images where segmentation depends heavily on absolute position and on tasks involving very thin structures. 

\subpara{Conclusions} 
\method performs multi-label segmentation of new 3D biomedical datasets from a few annotated examples, without task-specific training. We envision \method enabling researchers to rapidly annotate entire new volumetric datasets, where task-specific models are most often missing. Researchers could annotate a few representative volumes, automatically segment the rest, and refine predictions interactively as needed.

\section*{Acknowledgments}
This research was supported in part by Quanta Computer Inc., the National Institute of Biomedical Imaging and Bioengineering of the National Institutes of Health under award number R01EB033773, and the Office of the Director of the National Institutes of Health under award number S10OD038222. Hallee Wong was supported by a Next-Generation Medical Imaging Fellowship from the MIT Medical Imaging Initiative. Neel Dey was supported by an MGB Neuroscience Institute Translational Scholar Award. This work was supported by two seed fund grants from the MIT Office of Research Computing and Data. Some of the computation for this research was performed on computational hardware provided by the Massachusetts Life Sciences Center. The content is solely the responsibility of the authors and does not necessarily represent the official views of the National Institutes of Health.

{
    \small
    \bibliographystyle{ieeenat_fullname}
    \bibliography{main, datasets}
}

\clearpage
\maketitlesupplementary
\appendix

\MarkAppendixInTOC  
\setcounter{tocdepth}{2}
\AppendixOnlyTOC    


\section{Code}
Code and pre-trained weights are available at \href{https://segmento.csail.mit.edu}{https://segmento.csail.mit.edu}.

\section{Data}
\label{appendix:data}

\subsection{Data processing}
\label{appendix:data_processing}

We obtained 175 total 3D biomedical image segmentation datasets for training and evaluation from TeraMedical, a collection of biomedical imaging datasets from the web. After curation, we split the 172 remaining datasets into 159 for training (\cref{tab:train_datasets}) and 13 for evaluation (\cref{appendix:eval_data}). 

\subpara{Segmentation task definition}
We define a multi-label segmentation task as a unique combination of dataset, sub-dataset, modality, acquisition protocol, and multi-label segmentation map. During training and evaluation we sample the target and context examples from the same task. If a dataset contains multiple derivatives of the same scan, such as before and after registration to an atlas, we consider those different acquisition protocols and thus different segmentation tasks. Datasets may contain multiple sub-datasets corresponding to different patient populations or studies: for example, the BTCV~\cite{BTCV} dataset contains two sub-datasets of abdominal studies and pelvic studies that were collected from different patient populations and labeled different segmentation targets. When a dataset contains multiple multi-label maps for the same set of scans, we consider these to be different tasks. 

\subpara{Curation}
We performed manual quality control for 10 random examples from each multi-label segmentation task using FreeBrowse~\cite{wighton2026freebrowse}. We excluded tasks with image/label misalignment, corrupted headers, visibly incorrect or incomplete segmentations, or annotated targets that could not be seen in the corresponding imaging modality. From 162 initial training datasets, we removed 88 tasks, leaving 418 tasks from 159 datasets. 

\subpara{Splitting by subjects}
We split each dataset into 60\% train, 20\% validation, and 20\% test by subject (\cref{tab:data_split}). For datasets with overlapping scans (e.g., CADS provides new labels for many pre-existing datasets), we ensure the splitting of subjects is consistent across datasets. We used the ``train'' splits from the 159 training datasets to train \method. We use the ``validation'' splits from 10 validation datasets to select the best inference hyperparameters for \method and baselines, such as the number of context points to use at each context set size. We report final evaluation results across 13 held-out ``test'' splits of the 13 evaluation datasets to maximize the diversity of tasks and modalities in our evaluation set (\cref{appendix:eval_data}). No data from the 13 evaluation datasets was seen by \method or the pre-trained baselines (to our knowledge) during training.

\subpara{Training data sampling}
For real data, we use weighted hierarchical sampling to emphasize more challenging segmentation tasks during training. We manually assign each task to one of five categories based on perceived difficulty: (1) trivial, (2) abundant and doable, (3) average, (4) difficult, and (5) extremely difficult. 

We sample these categories with probabilities 5\%, 10\%, 20\%, 64\%, and 1\%, respectively. For the abundant category, which includes brain and abdominal datasets, we sample these two groups with equal  probability. After sampling the category, we then sample hierarchically by dataset, sub-dataset, modality, and finally multi-label segmentation map. 

\subpara{Image normalization}
For head \& neck and brain CT datasets, we apply random windowing during training, sampling the lower bound from [-100, 0] and the upper bound from [80, 250]. The same window is used for the target and context examples (\cref{tab:augmentations}). For other CT volumes, we clip the Hounsfield units to [-1024, 1024]. For all other modalities, we clip values to the 0th and 99.8th percentiles. Each volume is then min-max normalized to [0,1]. 

\subpara{Label handling}
For datasets with multi-annotator labels~\cite{CURVAS_3, LI_HCCSeg, MSSEG_1, ShiftsChallenge, Valdo_1, WMHChallenge}, we average the segmentation masks from different annotators. For datasets with overlapping label maps, such as lesions and the enclosing anatomy, we convert the labels to be non-overlapping by prioritizing the more localized labels~\cite{BreastDivider, Pediatric_CT_SEG}. 

During training, after sampling a target example and context examples, if there are any foreground labels that appear in the target but not the context set, we drop them by merging them into the background. If a label is smaller than 100 voxels in any of the examples (target or context), we merge it into the background for all examples in the task. 
For multi-label evaluation datasets, we excluded label classes where any instance of the label was smaller than 100 voxels. For single-label evaluation datasets such as AdrenalACC, we excluded scans where the label was smaller than 100 voxels. 

\subpara{Resolution}
We resize all data to be isotropic such that the longest side is 128 voxels long, and then pad with zeros to produce $128^3$ volumes. During evaluation, we resample (and pad) the native resolution data for inference to match the input size each method was trained on, and then we remove the padding and resample the prediction back to native resolution to calculate metrics. 

\subsection{Evaluation data}
\label{appendix:eval_data}

\begin{table*}
\caption{
\textbf{Evaluation datasets}. We assembled the following set of out-of-domain datasets to evaluate \method and baseline methods. For the relative size of datasets, we include the total number of unique scans (subject and modality pairs) and labels that each dataset has. These datasets were unseen by \method during training. 
The validation split of ten of the datasets was used for choosing inference hyperparameters for \method and the baselines; three datasets were \firstone{held out}. We report final results on the test splits of these 13 datasets.
}
\label{tab:eval_datasets}
\resizebox{\textwidth}{!}{%
\centering
\rowcolors{2}{white}{gray!15}
\begin{tabular}{p{4cm}p{9cm}ccp{2.5cm}}
    \toprule 
    \textbf{Dataset Name} & \textbf{Description} & \textbf{Scans} & \textbf{Labels} & \textbf{Modalities} 
    \\ 
    \midrule
    \emph{Unseen label \& modality combinations} & & & & \\
    \midrule
    NasalSeg~\cite{NasalSeg} & Nasal cavity and paranasal sinus segmentations & 119 & 5 & CT \\
    UT-EndoMRI~\cite{UT_EndoMRI_1, UT_EndoMRI_2} & Uterus segmentation in pelvic scans of endometriosis patients (D2-TCPW cohort) & 74 & 1 & MR-T2, MR-T2c \\
    \firstone{BoneHub Feet}~\cite{bonehub_feet_1, bonehub_feet_2} & Individual foot bone segmentations derived from surface mesh models of cadaver scans & 26 & 15 & CT
    \\ 
    \midrule
    \emph{Unseen species} & & & & \\
    \midrule
    MouseOrgans~\cite{MouseOrgans} & Whole-body segmentation of mice in $\mu$CT & 138 & 5 & $\mu$CT\\
    InsectAnatomy~\cite{InsectAnatomy} & Brain segmentation in ants & 50 & 1 & $\mu$CT \\
    \firstone{CochleaNet IHC}~\cite{roos2026cochleanet} & Segmentation of inner hair cells on 3D crops from light-sheet microscopy volumes of cleared mouse and gerbil cochleae, with the Vglut3 stain & 84 & 1 & Microscopy \\
    \midrule
    \emph{Unseen pathology \& devices} & & & & \\
    \midrule
    Pengwin~\cite{Pengwin} & Segmentation of pelvic bones in patients with fractures & 100 & 3 & CT \\
    EPISURG~\cite{EPISURG} & Resection cavity in post-op epilepsy patients & 126 & 1 & MR-T1 \\ 
    AdrenalACC~\cite{NCBI_Imaging_Data_Commons_adrenal_acc_ki67_seg_1, NCBI_Imaging_Data_Commons_adrenal_acc_ki67_seg_2} & Adrenocortical carcinoma (ACC) segmentations in abdominal scans & 51 & 1 & CT 
    \\
    HipImplant~\cite{TotalSegmentator_hip_implant} & Hip implant segmentation & 71 & 1 & CT \\
    \midrule 
    \emph{Unseen thin structures} & & & & \\
    \midrule
    SKM-TEA~\cite{SKM_TEA} & Cartilage and meniscus with tears in knee MRI & 310 & 6 & MR-qDESS \\
    OAIZIB-CM~\cite{OAIZIB_CM, OAIZIB_original} & Cartilage and bones (femur, tibia) in knee MRI & 404 & 5 & MR-DESS \\ 
    \firstone{TOM500}~\cite{zhang2025tom500} & Extraocular muscles, orbital fat, optic nerve, lacrimal gland, and eyeball in patients with thyroid eye disease & 500 & 9 & MR-T2\\
    \bottomrule
\end{tabular}
}
\end{table*}

We evaluate \method on 403 unique target volumes from 13 diverse datasets (\cref{tab:eval_datasets}).
For each evaluation dataset we describe how it is out-of-domain relative to the training data.

\subparanodot{NasalSeg~\cite{NasalSeg}} provides head CT scans with separate masks for the nasopharynx, each nasal cavity, and each maxillary sinus. All five structures were new segmentation targets for \method. Though trained on head and neck CT scans~\cite{HaN_Seg}, \method has not seen this field of view in training. 

\subparanodot{UT-EndoMRI~\cite{UT_EndoMRI_1,UT_EndoMRI_2}} tests a new modality and patient population for a seen anatomy, the uterus. During training, Segmento saw uterus masks on pelvic CT~\cite{BTCV} and uterus cavity masks on ultrasound~\cite{UterUS}, never on MRI or in patients with documented endometriosis. 

\subparanodot{BoneHub Feet~\cite{bonehub_feet_1,bonehub_feet_2}} provides CT scans of the foot with individual labels for each of the foot bones. \method's training data had no masks for individual foot bones in any modality. We combined the left and right labels for each bone due to variable foot positioning across scans. We split this dataset into 60\% training and 40\% test so that the number of test examples would be $\geq 10$. 

\subparanodot{CochleaNet IHC~\cite{roos2026cochleanet}} tests the ability of \method to generalize to an unseen cell type. It contains light-sheet microscopy images of individual hair cells from the cochlea of three mice and gerbils. We combined the cell instance annotations into semantic segmentation masks. \method was trained on a different cell type with pathology: lung cancer cells in fluorescence microscopy~\cite{Flu_C3DH_A549}.

\subparanodot{MouseOrgans~\cite{MouseOrgans}} tests heart, lung, liver, kidney, and intestine segmentation in $\mu$CT images of mice at sub-millimeter resolution. This species was not seen during training.

\subparanodot{InsectAnatomy~\cite{InsectAnatomy}} contains whole-brain labels for ants imaged by $\mu$CT. This species was not seen during training. 

\subparanodot{Pengwin~\cite{Pengwin}} contains CT scans of patients with pelvic fractures. The original labeling protocol assigns separate labels to each bone fragment. We merged the instance labels into three semantic classes based on the bone origin. Although hip bones appeared in training CT scans, Pengwin contains fractured bones with displaced fragments. 

\subparanodot{EPISURG~\cite{EPISURG}} 
tests \method on an unseen segmentation target: postoperative brain MRI with resection cavity masks from patients with drug-resistant epilepsy. Although \method was trained on brain MRI, we excluded resection cavity labels from training~\cite{BraTS_2024_GLI, ReMIND_1}. The training volumes with resection cavity were from glioma patients and those with brain metastases, meningiomas, and hematolymphoid tumors. None of the brain datasets used during training explicitly focus on epilepsy patients.

\subparanodot{AdrenalACC~\cite{NCBI_Imaging_Data_Commons_adrenal_acc_ki67_seg_1,NCBI_Imaging_Data_Commons_adrenal_acc_ki67_seg_2}} 
tests the ability of \method to identify a new pathology on a familiar organ. While \method trained on a dataset including the adrenal glands~\cite{AMOS}, this dataset provides labels for adrenocortical carcinoma. 

\subparanodot{HipImplant~\cite{TotalSegmentator_hip_implant}} tests the ability of \method to identify exogenous objects in the lower extremities. The dataset contains CT scans of patients with surgically-placed hip implants. \method trained on hip bone and femur masks from DAPAtlas CT~\cite{autoPET,DAPAtlas_1}, and breast-implant masks from CADS~\cite{xu2026cads}, but no training dataset provided masks for implants in the lower extremities. 

\subparanodot{SKM-TEA~\cite{SKM_TEA}} provides 6 new anatomical segmentation targets (cartilage and menisci) in knees with 2 pathologies new to \method (cartilage lesions and meniscal tears), and a new modality.

\subparanodot{OAIZIB-CM~\cite{OAIZIB_CM, OAIZIB_original}} tests the ability of \method to segment three new cartilaginous targets in DESS MRI and in the context of a new pathology: osteoarthritis. 

\subparanodot{TOM500~\cite{zhang2025tom500}} 
contains 6 new segmentation targets (orbital fat and five extraocular muscle groups) on T2 MRI scans of patients with thyroid eye disease. \method was trained on eyeball, optic nerve, and lacrimal gland segmentation tasks on CT but not on MRI. We do not train on any datasets explicitly centered on this region of the body or the extraocular muscles and orbital fat labels used in this evaluation.

\begin{table*}
    \footnotesize
    \centering
    \caption{
    \textbf{Dataset split overview}. Each dataset was split into 60\% train, 20\% validation and 20\% test by subject. Data from the ``train'' splits of the 159 training datasets were used to train the models. The \method models did not see any data from the validation datasets or test datasets during training. Data from the ``validation'' split of the 10 validation datasets was used for selecting the best inference approach for each baseline. We report final results on the held-out test splits of 13  evaluation datasets: data from the ``test'' splits of the 10  validation datasets and the ``test'' splits of the 3 test datasets. To train the fully-supervised \secondone{nnU-Net} baselines, we used the training split of the 13 evaluation datasets.
    }
    \label{tab:data_split}
    \resizebox{\textwidth}{!}{
    \begin{tabular}{p{2cm}p{1.5cm}|p{3cm}|p{4cm}|p{2.5cm}}
        & & \multicolumn{3}{c}{Split within each dataset by subject}
        \\
        \toprule
        Dataset Group & No. Datasets & {\centering Training Split (60\%)} & Validation Split (20\%) & Test Split (20\%)  \\
        \midrule
        Training Datasets & 159 & \firstone{\methodabbrv} training & \firstone{\methodabbrv} model selection & Not used  \\
        \hline
        Validation Datasets & 10 & \secondone{nnU-Net} training, context set in evaluation & \firstone{\methodabbrv} and baselines hyperparameter selection, ablation results & Targets in evaluation 
        \\ 
        \hline
        Test Datasets & 3 & \secondone{nnU-Net} training, context set in evaluation & Not used & Targets in evaluation 
        \\
        \bottomrule
    \end{tabular}
    }  
\end{table*}

\subsection{Synthetic data generation}
\label{appendix:synth_data}

\begin{figure*}
    \centering
    \includegraphics[width=\linewidth]{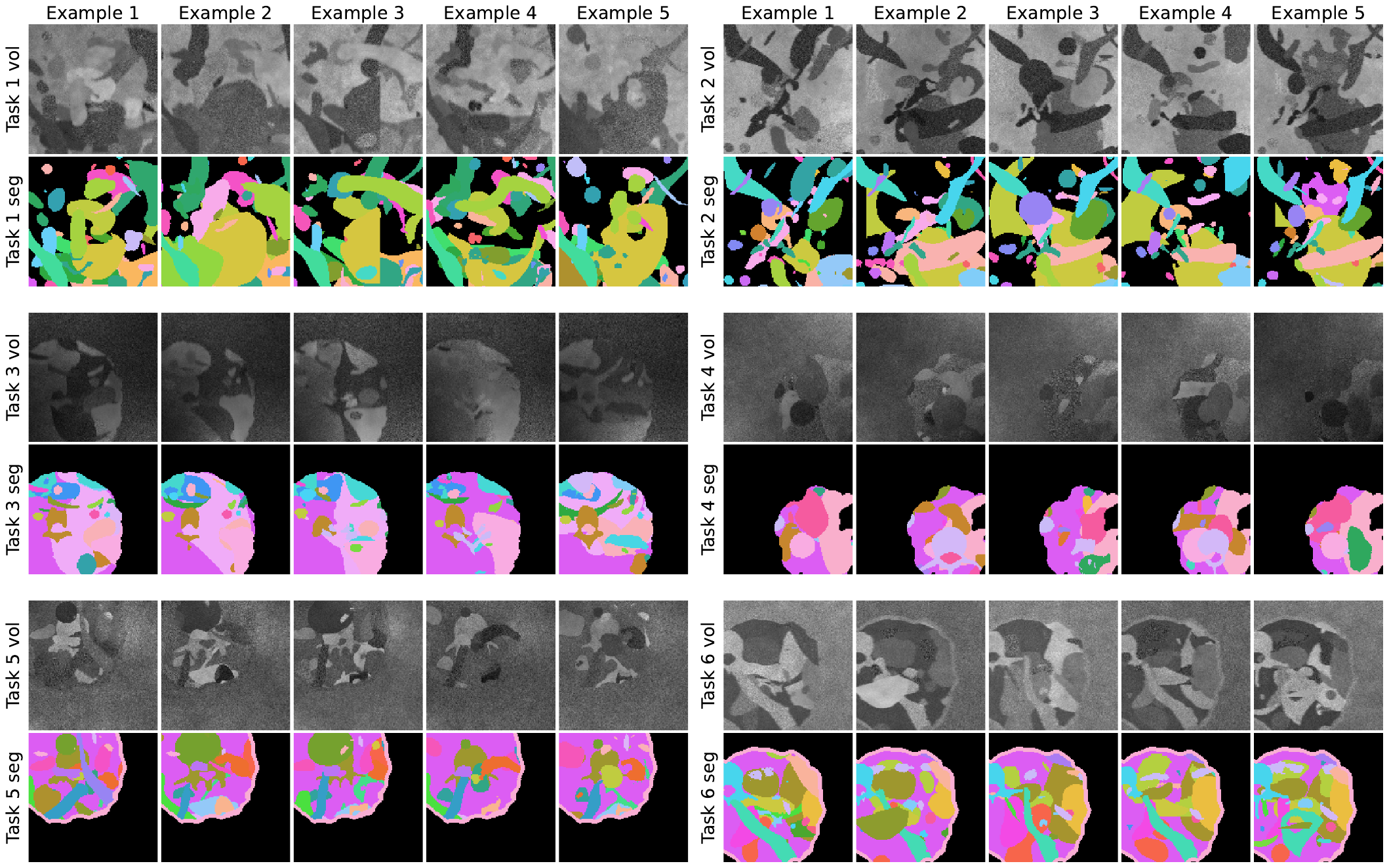}
    \caption{\textbf{Synthetic data examples}.}
    \label{fig:more_synth_examples}
\end{figure*}

We generated $1{,}000$ synthetic segmentation tasks, each containing 19 examples of size $128^3$ voxels for training. \cref{fig:more_synth_examples} shows examples of synthetic tasks. Synthetic data was not used in the evaluations. 

\subpara{Label ensembles}
We source shape templates from the CT label maps of TotalSegmentator (v2)~\cite{wasserthal2023totalsegmentator} at native resolution. For each task, we draw 100 synthetic label classes uniformly with replacement from the 114 TotalSegmentator labels, so one real class can appear as more than one synthetic class. For each synthetic class, we draw one centroid uniformly within the $128^3$ grid and center that class on it in every label map of the task. In each label map, the template for a class comes from a randomly chosen scan that contains it. Voxels outside the grid are cropped, and where templates overlap, the class drawn later overwrites the earlier one. Because of overlap and cropping, the average number of labels per task is $85.6 \pm 13.1$.

We apply a foreground mask, shared by all label maps of the task, to $2/3$ of tasks. The mask is a sphere with a radius drawn uniformly from $[48,72]$ voxels and center offset from the grid center by an integer drawn uniformly from $[-32, 32]$ voxels per axis. The sphere is deformed by a multi-scale random displacement field (scales of 8, 16, and 32 voxels, per-scale standard deviation drawn from $\mathcal{U}[1, 5]$ voxels) and median filtered. Voxels outside the mask become background, and voxels inside the mask that no template covers become an additional label. In half of the masked tasks, we add a layer-like label: the voxels between the mask dilated and the mask eroded by a ball of radius $r \in \{2, 3, 4\}$ voxels. Overall, $1/3$ of tasks have no mask, $1/3$ have a mask only, and $1/3$ have a mask and a layer label.

\subpara{Volume generation}
We generate each volume from its label map through the following steps:
\begin{enumerate}
    \item \emph{GMM.} Every voxel of label $k$ in volume $i$ is set to $\mu_k^i = \bar{\mu}_k + \epsilon^i_{k,1}$. The volume is blurred with an anisotropic Gaussian kernel, and independent Gaussian noise with standard deviation $\sigma_k^i = \bar{\sigma}_k \exp(\epsilon^i_{k,2})$ is added at each voxel. The background has its own component.
    \item \emph{Multi-scale Brownian noise.} We multiply the volume by $1 + 0.02\,P$, where $P$ is the sum of Gaussian noise fields drawn on grids $s \in \{4, 8, 16, 32\}$ times coarser than the volume and trilinearly upsampled~\cite{perlin1985image}.
    \item \emph{Gamma augmentation.} We shift intensities so that the task minimum is 0 and apply $x \mapsto x^{\gamma}$.
    \item \emph{Bias field augmentation.} We multiply by $\exp(B)$, where $B$ is a Gaussian field on a grid of $\lfloor 128/r \rfloor^3$ points, trilinearly upsampled to the volume size $128^3$.
\end{enumerate}
Afterwards, each volume is min-max normalized to $[0,1]$.
\cref{tab:synth_params} lists the parameters and whether each is drawn once per task or independently per volume.

\section{Experimental setup}
\label{appendix:experimental_setup}

\subsection{Task augmentations}
\label{appendix:augs}

\method was trained with the task augmentations described in \cref{tab:augmentations}. Task augmentations are sampled once for each task and applied identically to the target and context examples~\cite{universeg}. 

\begin{table}
    \centering
    \caption{\textbf{Synthetic volume generation parameters.} \emph{Task}: drawn once and shared by all volumes in a task. \emph{Volume}: drawn independently for each volume.}
    \label{tab:synth_params}
    \rowcolors{2}{gray!15}{white}
    \resizebox{\linewidth}{!}{%
    \begin{tabular}{llc}
        \toprule
        Parameter & Distribution & Drawn per \\
        \midrule
        GMM base mean $\bar{\mu}_k$ & $\mathcal{U}[25, 225]$ & task \\
        GMM base std.\ $\bar{\sigma}_k$ & $\mathcal{U}[5, 25]$ & task \\
        Mean perturbation $\epsilon^i_{k,1}$ & $\mathcal{N}(0, 10^2)$ & volume \\
        Log-std.\ perturbation $\epsilon^i_{k,2}$ & $\mathcal{N}(0, 0.1^2)$ & volume \\
        Blur $\sigma$ per axis (voxels) & $\mathcal{U}[0, 1]$ & task \\
        Multi-scale noise std.\ per scale & $\mathcal{U}[0, 5]$ & task \\
        Multi-scale noise field $P$ & --- & volume \\
        Gamma exponent $\log \gamma$ & $\mathcal{N}(0, 0.25^2)$ & task \\
        Bias field grid spacing $r$ (voxels) & $\mathcal{U}\{20, \dots, 60\}$ & task \\
        Bias field std.\ $\sigma_B$ & $0.3\,|z|,\ z \sim \mathcal{N}(0, 1)$ & task \\
        Bias field values $B$ & $\mathcal{N}(0, \sigma_B^2)$ & task \\
        \bottomrule
    \end{tabular}}
\end{table}

\begin{table}
    \centering
    \caption{\textbf{Augmentations used to train \method.} Task augmentations are sampled once for each task and applied identically to the target and all of its context examples to increase the diversity of tasks. Each augmentation is applied with probability $p$, with parameters sampled uniformly from the ranges shown. Affine rotation, shear, translation, and scale are sampled independently per axis. Intensities are rescaled to $[0, 1]$ after the task augmentations. Augmentations are applied to real and synthetic tasks alike.}
    \label{tab:augmentations}
    \resizebox{\linewidth}{!}{
    \begin{tabular}{lcc}
    \toprule
    \textbf{Augmentations} & $p$ & Parameters\\
    \midrule
    \cellcolor{gray!15} & \cellcolor{gray!15} & \cellcolor{gray!15} $\text{low} \in [-100, 0]$ HU \\
    \cellcolor{gray!15} & \cellcolor{gray!15} & \cellcolor{gray!15} $\text{high} \in [80, 250]$ HU \\
    \multirow{-3}{*}{\cellcolor{gray!15}Random CT Window} & \multirow{-3}{*}{\cellcolor{gray!15}1} & \cellcolor{gray!15} head and neck, brain CT tasks only \\
    \cellcolor{white} & \cellcolor{white} & \cellcolor{white} $\text{angle} \in \{90^\circ, 180^\circ, 270^\circ\}$ \\
    \multirow{-2}{*}{\cellcolor{white}Random $90^\circ$ Rotation} & \multirow{-2}{*}{\cellcolor{white}0.15} & \cellcolor{white} $\text{axes} = (0, 1)$ \\
    \cellcolor{gray!15}Random Axis Flip & \cellcolor{gray!15}0.15 & \cellcolor{gray!15} $\text{axis} \in \{0, 1, 2\}$ \\
    \cellcolor{white} & \cellcolor{white} & \cellcolor{white} $\text{rotation} \in [-45^\circ, 45^\circ]$ \\
    \cellcolor{white} & \cellcolor{white} & \cellcolor{white} $\text{shear} \in [-0.4, 0.4]$ \\
    \cellcolor{white} & \cellcolor{white} & \cellcolor{white} $\text{translation} \in [-5, 5]$ voxels \\
    \multirow{-4}{*}{\cellcolor{white}Random Affine} & \multirow{-4}{*}{\cellcolor{white}0.15} & \cellcolor{white} $\text{scale} \in [0.8, 1.2]$ \\
    \cellcolor{gray!15}Simulate Low Resolution & \cellcolor{gray!15}0.15 & \cellcolor{gray!15} $\text{zoom} \in [0.8, 1]$ \\
    \cellcolor{white} & \cellcolor{white} & \cellcolor{white} $\mu \in [-0.1, 0.1]$ \\
    \multirow{-2}{*}{\cellcolor{white}Gaussian Noise} & \multirow{-2}{*}{\cellcolor{white}0.15} & \cellcolor{white} $\sigma \in [0, 0.05]$ \\
    \cellcolor{gray!15} & \cellcolor{gray!15} & \cellcolor{gray!15} $\text{degree} = 3$ \\
    \multirow{-2}{*}{\cellcolor{gray!15}Bias Field} & \multirow{-2}{*}{\cellcolor{gray!15}0.15} & \cellcolor{gray!15} $\text{coefficients} \in [0, 0.2]$ \\
    \cellcolor{white}Gibbs Ringing & \cellcolor{white}0.15 & \cellcolor{white} $\alpha \in [0, 0.33]$ \\
    \cellcolor{gray!15}Gamma Contrast & \cellcolor{gray!15}0.15 & \cellcolor{gray!15} $\gamma \in [0.5, 1]$ \\
    \cellcolor{white}Gaussian Blur & \cellcolor{white}0.15 & \cellcolor{white} $\sigma \in [0, 0.1]$ \\
    \cellcolor{gray!15} & \cellcolor{gray!15} & \cellcolor{gray!15} $\alpha \in [1, 10]$ \\
    \cellcolor{gray!15} & \cellcolor{gray!15} & \cellcolor{gray!15} $\sigma_1 \in [0.5, 1]$ \\
    \multirow{-3}{*}{\cellcolor{gray!15}Gaussian Sharpening} & \multirow{-3}{*}{\cellcolor{gray!15}0.15} & \cellcolor{gray!15} $\sigma_2 \in [0.5, \sigma_1]$ \\
    \cellcolor{white} & \cellcolor{white} & \cellcolor{white} $k \in \{1, 3\}$ \\
    \cellcolor{white} & \cellcolor{white} & \cellcolor{white} Kaiming-normal weights \\
    \multirow{-3}{*}{\cellcolor{white}Random Convolution~\citep{xu2020robust}} & \multirow{-3}{*}{\cellcolor{white}0.15} & \cellcolor{white} $\text{mixing} \in [0, 1]$ \\
    \bottomrule
    \end{tabular}
    }
    
\end{table}

\subsection{Architecture}

\subpara{Encoder}
The volumetric encoder uses a U-Net architecture with an encoder-decoder structure with skip connections and five downsampling steps~\cite{ronneberger2015u}. An initial convolution maps the input volume to 32 features. Each level consists of two convolutional layers with instance normalization and ReLU activations. We use $3^3$ convolutional kernels, and the number of features doubles at each level; the decoder mirrors these widths. We use average pooling for downsampling and trilinear upsampling. A final convolution produces $b=32$ features per voxel, and layer normalization over the channels of each voxel, with learned scale and shift, normalizes these features before they enter the segmentation head.

\subpara{Segmentation head}
The transformer block is a single pre-norm block with standard multi-head scaled dot-product attention~\cite{vaswani2017attention} ($M$ heads of width $e_h$) and a two-layer feed-forward network with a GELU activation~\cite{hendrycks2016gaussian} and hidden width $e_{\mathrm{ff}}$. \cref{tab:architecture_params} describes the parameters. The segmentation head has no label embedding and no positional encoding, so it treats each label's context voxels as an unordered set. Target voxels do not attend to each other.

\begin{table*}[t]
    \centering
    \caption{\textbf{Segmentation head hyperparameters and parameter counts.}}
    \label{tab:architecture_params}
    \rowcolors{2}{gray!15}{white}
    \begin{tabular}{llr}
    \toprule
    Component & Setting & Parameters \\
    \midrule
    Encoder output norm & LayerNorm, $b = 32$ & 64 \\
    Input projection $W_E$ & $b \to e$, $e = 128$ & 4{,}224 \\
    LayerNorms $\mathrm{LN}_{\mathrm{q}}, \mathrm{LN}_{\mathrm{kv}}, \mathrm{LN}_{\mathrm{f}}, \mathrm{LN}_{\mathrm{o}}$ & dimension $e$ & 1{,}024 \\
    Multi-head attention & $M = 8$ heads, $e_h = 16$, attention dropout 0.1 & 66{,}048 \\
    FFN & $e \to e_{\mathrm{ff}} \to e$, $e_{\mathrm{ff}} = 512$, GELU & 131{,}712 \\
    Readout $w$ & $e \to 1$ & 129 \\
    \midrule
    Segmentation head total & & 203{,}201 \\
    Encoder $f_\theta$ & & 94{,}369{,}568 \\
    \bottomrule
    \end{tabular}
\end{table*}

\subsection{Training}
We optimize the loss using AdamW with a weight decay of 0.01 and a cosine annealing learning rate schedule starting from $0.0005$ and annealing to zero over 500 epochs. We learn both the encoder and segmentation head weights. During each epoch we train on 1{,}000 target-context set pairs with batch size 1; each batch contains one target example and 4 context examples. Training takes approximately 3.5 days on one H200 GPU using bfloat16 mixed precision.

\subsection{Baselines}
\label{appendix:baselines}

We provide additional details on the baselines' evaluation. 

\subpara{Medverse~\cite{hu2025medverse}}
We explored both native-resolution inference using Medverse's auto-regressive inference procedure as well as resampling the input to $128^3$ for inference. Medverse was trained on $128^3$ size inputs. On validation data, we found the performance was better resizing to $128^3$ for inference, so we use this method in the evaluations. 

\subpara{Weak-ICL~\cite{hu2025weakicl}} 
We evaluate both the bounding box and point prompt versions of Weak-ICL. We follow the procedure described by the authors for sampling slices and then sampling points or 2D boxes for each slice. We use the validation data to select the best number of prompt slices per example (with a maximum of 64) at each context set size.

\subpara{MASS~\cite{gao2026learning}}
Our evaluation of MASS runs its released inference pipeline: resampling to 1.5\,mm, a body crop and $128^3$ sliding window inference. We do not use the connected component post-processing option, because we found it hurt Dice scores on the validation data. 

\subpara{nnU-Net~\cite{isensee_nnunet_2021}}
We train nnU-Net on samples of different sizes. For each context size $n$, we train 3 nnU-Nets with different random seeds on different random samples of $n$ training examples from each multi-label segmentation task. We report results averaged across the 3 models. For segmentation tasks with separate left and right labels, we disabled flipping augmentations in the nnU-Net training pipeline.

\subpara{Excluded baselines}
We do not compare to Iris~\cite{gao2025show}, a method for 3D in-context segmentation of medical images, because the code and weights were not publicly available. 

\subsection{Evaluation}

\subpara{Metrics} 
To measure segmentation quality, we use both the area-based Dice score~\cite{dices1945measures} and the boundary-based metric, Normalized Surface Distance (NSD)~\cite{antonelli2022medical}. For each target test example, we make 3 predictions with different random seeds when sampling the context set.

\subpara{Inference resolution} 
For methods trained on a fixed input resolution, we resize the data to the training data resolution to perform inference and then resample the prediction back to the original voxel spacing before calculating metrics.

\method, UniMedSeg, Medverse, Neuroverse3D and Weak-ICL were all trained on volumes resized to $128^3$. nnInteractive was trained on $192^3$ crops; we employ the authors' AutoZoom protocol at inference time for larger volumes. 

\subpara{Averaging} When reporting average performance for a dataset or across multiple datasets, we averaged metrics hierarchically by scan, modality, sub-dataset, and then dataset. 

\subpara{Confidence intervals} 
We calculate 95\% confidence intervals by bootstrapping over scans stratified by dataset with 200 bootstrap runs.

\section{Experiments}
\label{appendix:experiments}

We show quantitative results by individual dataset and additional example predictions. We also provide additional experiment-specific setup details as needed.

\subsection{In-context segmentation performance}

\subpara{Additional setup details}
For \method and Weak-ICL, we report the results using the number of context points (or boxes) that achieved the highest Dice on the validation split for each context size. Weak-ICL samples slices and then places prompts on each component of the label in that slice. We tested using 1, 2, 4, 5, 8, 16, 32, and 64 slices per example. For the point variant, 16 prompt slices produced the best Dice at context size 1 and 8 prompt slices produced the highest Dice for context sizes $>1$. For the box variant, the best number of prompt slices was 64 for all context sizes tested on the validation data.
For \method, we tested 256, 512, 1024, 2048, 4096, and 8192 total context points as well as using all possible context points. Results on the validation split were similar to \cref{fig:context_size_and_points}, with the best performance at context size 1 being 512 points and all points for all other context set sizes. 

\begin{figure}
    \centering
    \includegraphics[width=\linewidth]{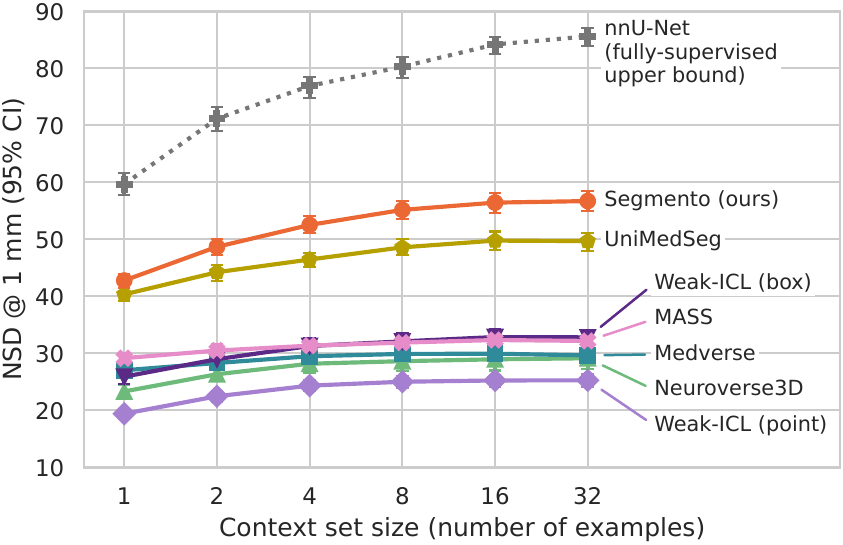}
    \caption{\textbf{NSD vs. context set size across 13 evaluation datasets.}}
    \label{fig:icl_nsd}
\end{figure}

\begin{figure*}
    \begin{subfigure}{\textwidth}
        \centering
        \includegraphics[width=0.95\linewidth]{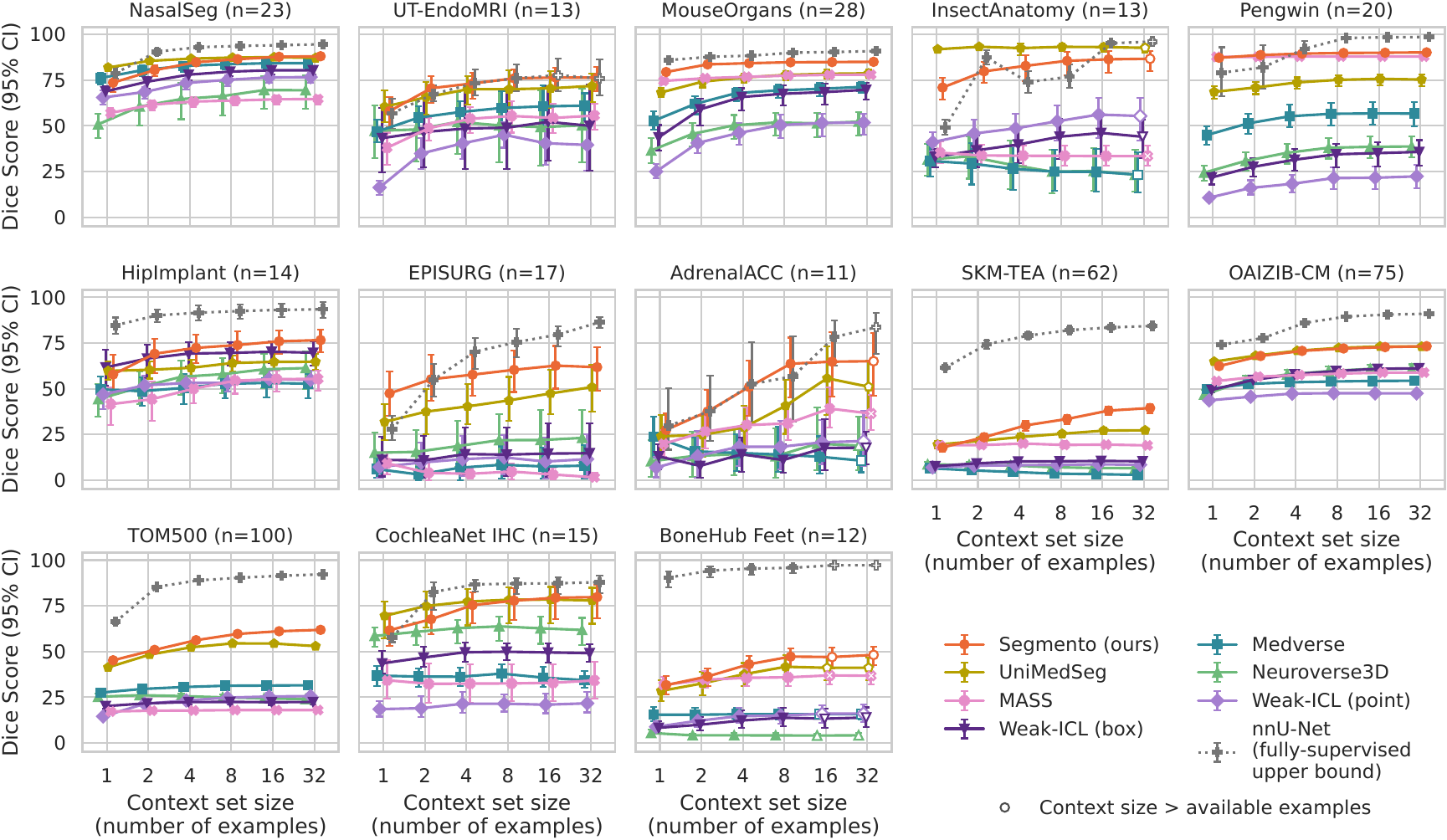}
        \caption{\textbf{Dice score vs. context set size. \vspace{2em}}}
    \end{subfigure}
    ~
    \begin{subfigure}{\textwidth}
        \centering
        \includegraphics[width=0.95\linewidth]{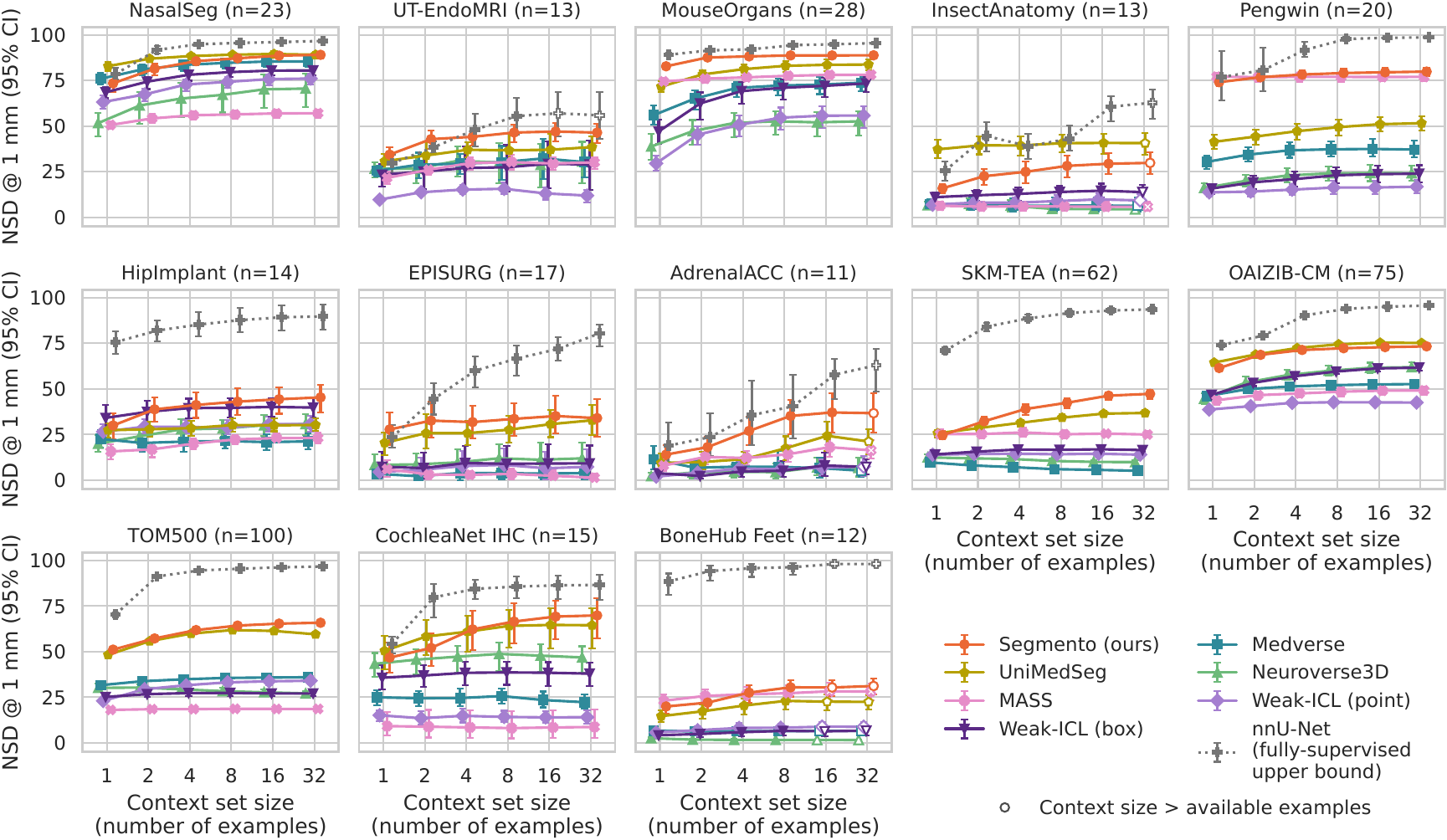}
        \caption{\textbf{NSD with 1 mm tolerance vs. context set size.}}
    \end{subfigure}
    \centering
    \caption{\textbf{In-context segmentation performance by dataset}. Context examples are sampled \emph{with} replacement from a different split than the $n$ target samples. Error bars show 95\% CI from bootstrapping over scans.}
    \label{fig:icl_by_dataset}
\end{figure*}

\subpara{Additional quantitative results}
We see similar trends in the relative performance of methods using both Dice score and NSD to measure segmentation quality. \cref{fig:icl_nsd} shows in-context segmentation performance of \method and baselines across all datasets using NSD with a 1 mm tolerance. 
\cref{fig:icl_by_dataset} shows in-context segmentation performance by dataset. \

\begin{figure*}
    \centering
    \includegraphics[height=8.5in]{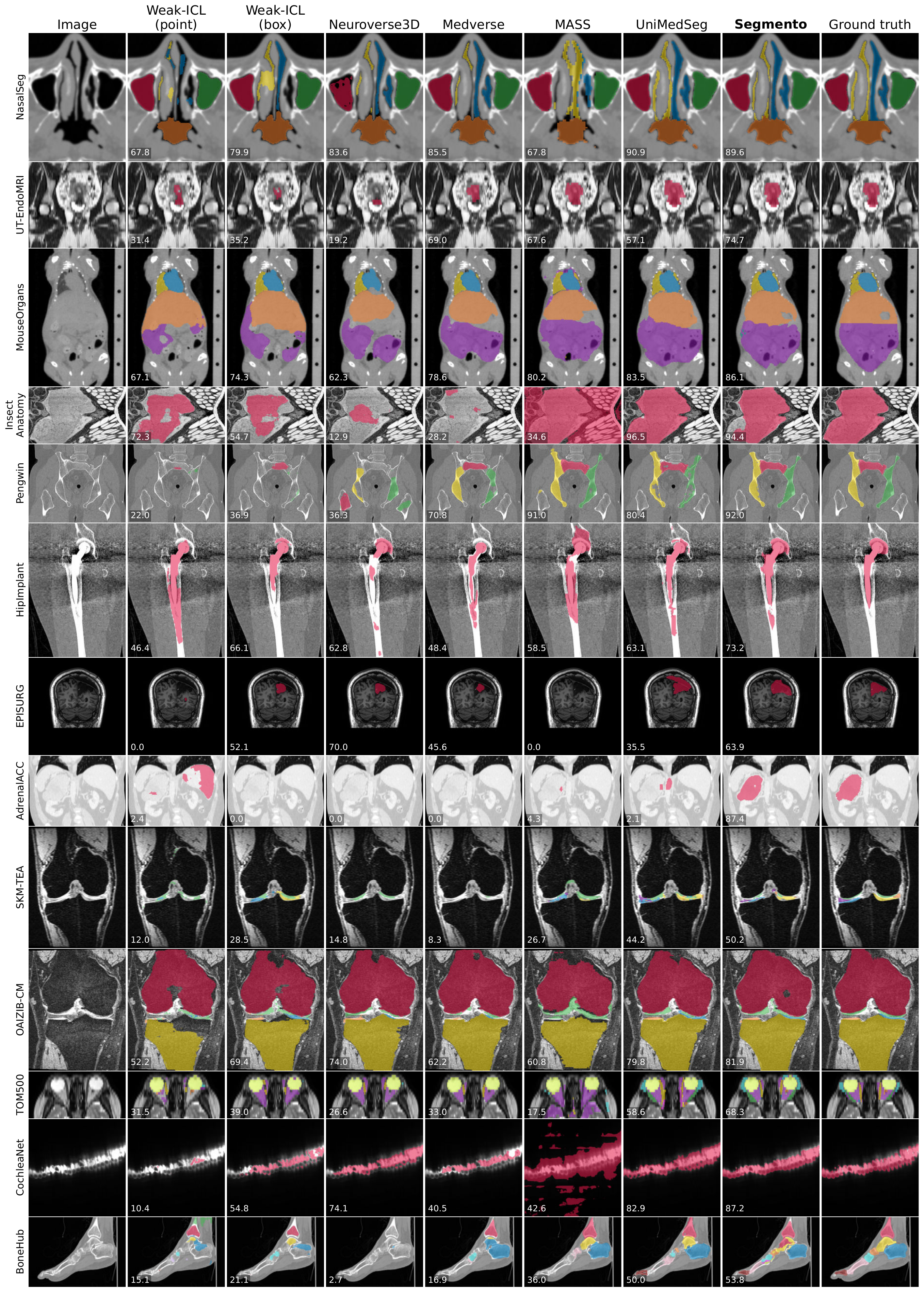}
    \caption{
    \textbf{Example predictions with context size 8}. 
    We show predictions for representative test examples from each of our 13 unseen evaluation datasets. We visualize the context set for each segmentation task in \cref{fig:context_grid}. For \method, we use all context points available.
    }
    \label{fig:more_example_predictions}
\end{figure*}

\begin{figure*}
    \centering
    \includegraphics[height=8.75in]{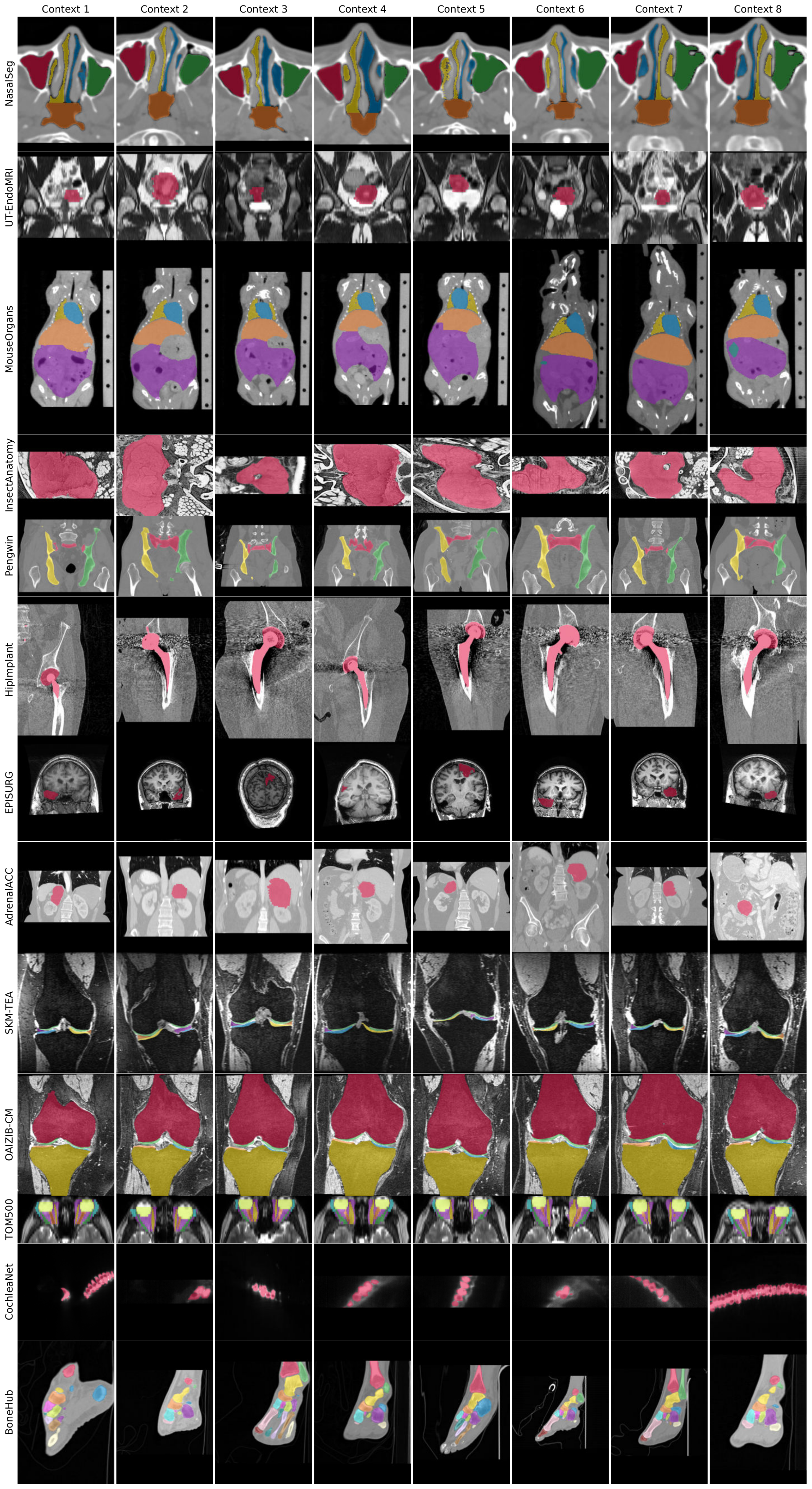}
    \caption{\textbf{Context sets} used for the in-context predictions in \cref{fig:example_predictions} of the main paper, \cref{fig:more_example_predictions}, and \cref{fig:example_predictions_interactive}.}
    \label{fig:context_grid}
\end{figure*}

\subpara{Example predictions}
\cref{fig:more_example_predictions} shows predictions for a representative test example from each of the 13 evaluation datasets. We visualize the context sets used to make these predictions in \cref{fig:context_grid} to show the diversity of context examples.

\subsection{Computational efficiency}

\begin{figure*}
    \centering
    \includegraphics[width=\linewidth]{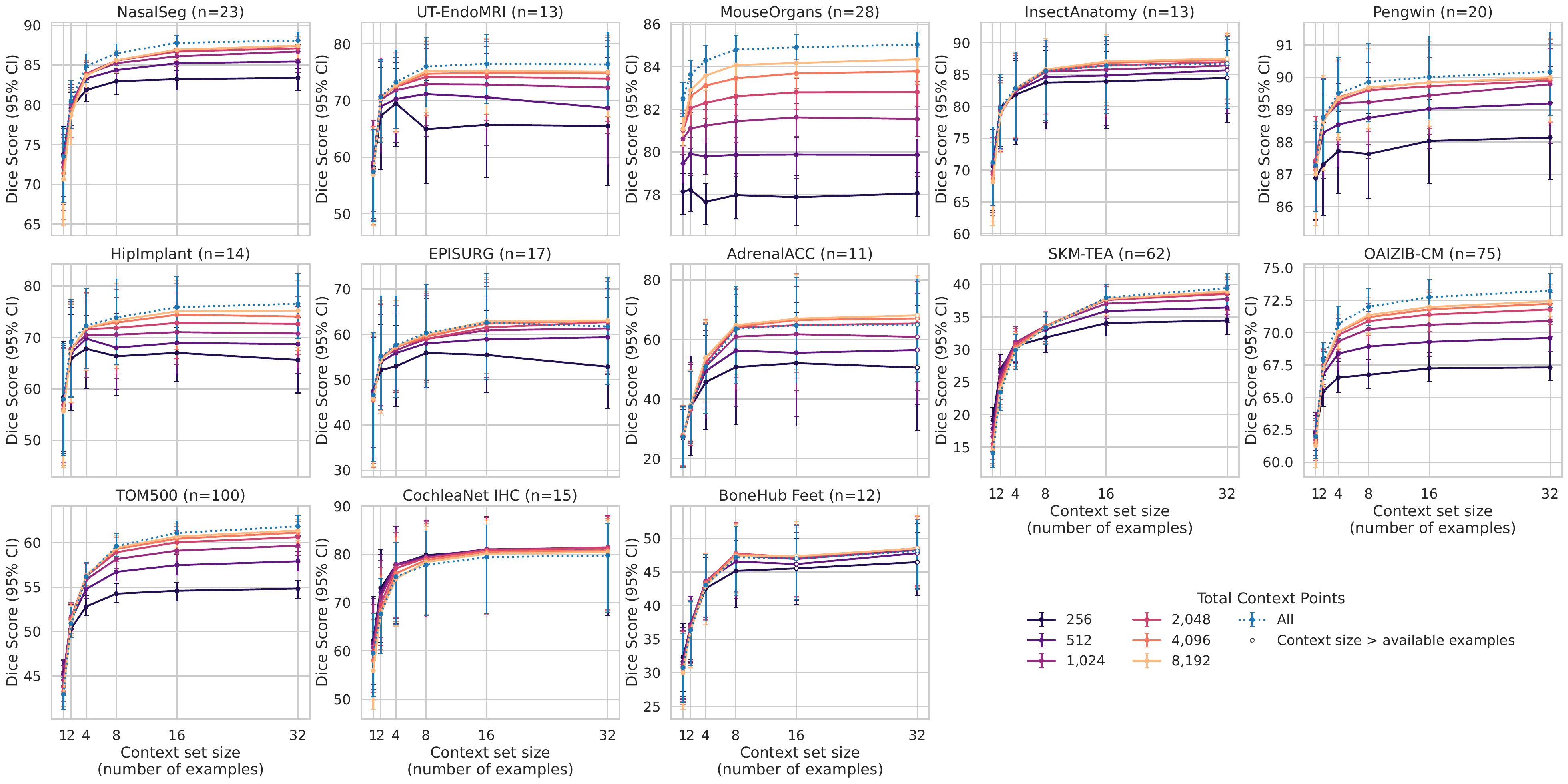}
    \caption{
    \textbf{\method performance with different context set sizes and numbers of context points}. 
    }
    \label{fig:analysis_by_dataset}
\end{figure*}

\subpara{Varying the number of context points}
\cref{fig:analysis_by_dataset} shows the effect on \method of varying the total number of context points at different context set sizes. We see similar trends across datasets where increasing the total number of context points is more impactful at larger context set sizes.

\subpara{Computational efficiency compared to baselines}
%
\cref{tab:inference_runtime_all_test_10_cs8} shows an extended version of \cref{tab:inference_runtime} from the main paper with TFLOPs included. 

\begin{table*}
    \centering
    \caption{
    \textbf{Computation for multi-label inference across the evaluation datasets}. 
    We evaluate inference runtime and memory usage with a context size of 8 on the evaluation datasets using an NVIDIA A100 80GB GPU. Every method is timed end-to-end on 10 random test targets and context sets drawn at random from each task. nnU-Net training time (14 hours on average) is excluded. Runtime is the mean over datasets of each dataset's mean runtime ($\pm$ standard deviation across datasets), VRAM the peak over all episodes and TFLOPs the mean over datasets. Dice is the mean over datasets $\pm$ standard error from bootstrapping over scans stratified by dataset.
    }
    \centering
    \label{tab:inference_runtime_all_test_10_cs8}
    \begin{tabular}{p{3.25cm}|c|c|c|c|c}
    \toprule
     Method & Param & VRAM & Runtime (s) & TFLOPs & Dice \\
     \midrule
     nnU-Net~\cite{isensee_nnunet_2021} & 30.7--43.5M & 8.1 GiB & $19.97 \pm 27.03$ & 127.4 & $85.4 \pm 1.4$ \\
     \midrule
     Weak-ICL (point)~\cite{hu2025weakicl} & 70.9M & 12.8 GiB & $1.64 \pm 1.50$ & 40.4 & $34.3 \pm 1.0$ \\
     Neuroverse3D~\cite{hu2025neuroverse3d} & 70.9M & 12.7 GiB & $1.46 \pm 1.34$ & 40.4 & $37.2 \pm 1.5$ \\
     Medverse~\cite{hu2025medverse} & 71.1M & 9.1 GiB & $1.76 \pm 1.67$ & 40.8 & $39.4 \pm 1.1$ \\
     Weak-ICL (box)~\cite{hu2025weakicl} & 70.9M & 12.8 GiB & $1.92 \pm 1.68$ & 40.4 & $40.4 \pm 1.4$ \\
     MASS~\cite{gao2026learning} & 120.1M & \textbf{6.5 GiB} & $14.23 \pm 15.48$ & 145.1 & $44.0 \pm 0.8$ \\
     UniMedSeg~\cite{li2026unimedseg} & 29.1M & 7.4 GiB & $6.62 \pm 6.57$ & 109.6 & $63.4 \pm 1.0$ \\
     \midrule
     \textbf{\method (ours)} & & & & & \\
     \quad 1,024 points/class & 94.6M & 9.2 GiB & $\mathbf{1.05 \pm 0.30}$ & \textbf{21.7} & $68.7 \pm 1.0$ \\
     \quad 2,048 points/class & 94.6M & 9.2 GiB & $1.15 \pm 0.38$ & 27.4 & $69.5 \pm 1.0$ \\
     \quad 4,096 points/class & 94.6M & 9.2 GiB & $1.34 \pm 0.53$ & 38.7 & $69.7 \pm 1.0$ \\
     \quad 8,192 points/class & 94.6M & 9.2 GiB & $1.73 \pm 0.85$ & 61.4 & $69.9 \pm 1.0$ \\
     \quad all points/class & 94.6M & 19.2 GiB & $145.96 \pm 72.78$ & 7724.6 & $\mathbf{70.0 \pm 1.1}$ \\
     \bottomrule
\end{tabular}
\end{table*}

\subsection{Reducing annotation requirements}

\begin{figure*}
    \centering
    \includegraphics[width=\linewidth]{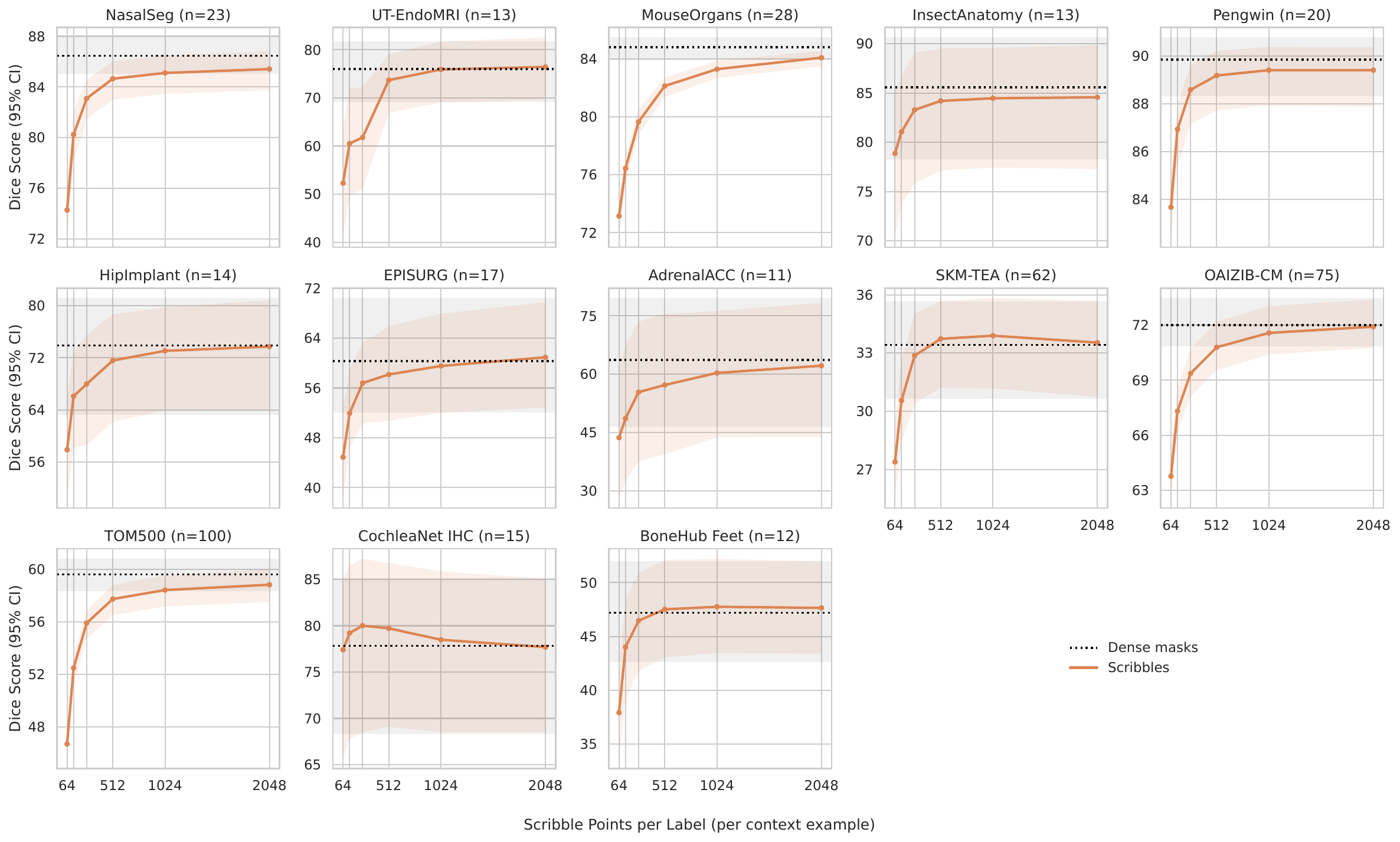}
    \caption{\textbf{In-context segmentation from scribble annotations by dataset.} We show results with context set size 8. \emph{Dense masks} (black dotted) uses all points from the context set's ground truth segmentation masks to make predictions. \emph{Scribbles} (orange solid) uses context points sampled from scribbles drawn on the context set: for each point budget $x$, we draw scribbles until the number of voxels covered is $\geq x$, then we sample $x$ voxels exactly to serve as context points. }
    \label{fig:scribbles_by_dataset}
\end{figure*}

\subpara{Additional results}
\cref{fig:scribbles_by_dataset} shows results by dataset with similar trends to the overall results in \cref{fig:scribble_results} in the main paper. Segmentation quality improves as the number of context points from the scribble annotations increases.

\begin{figure*}
\centering
    \includegraphics[height=8.5in]{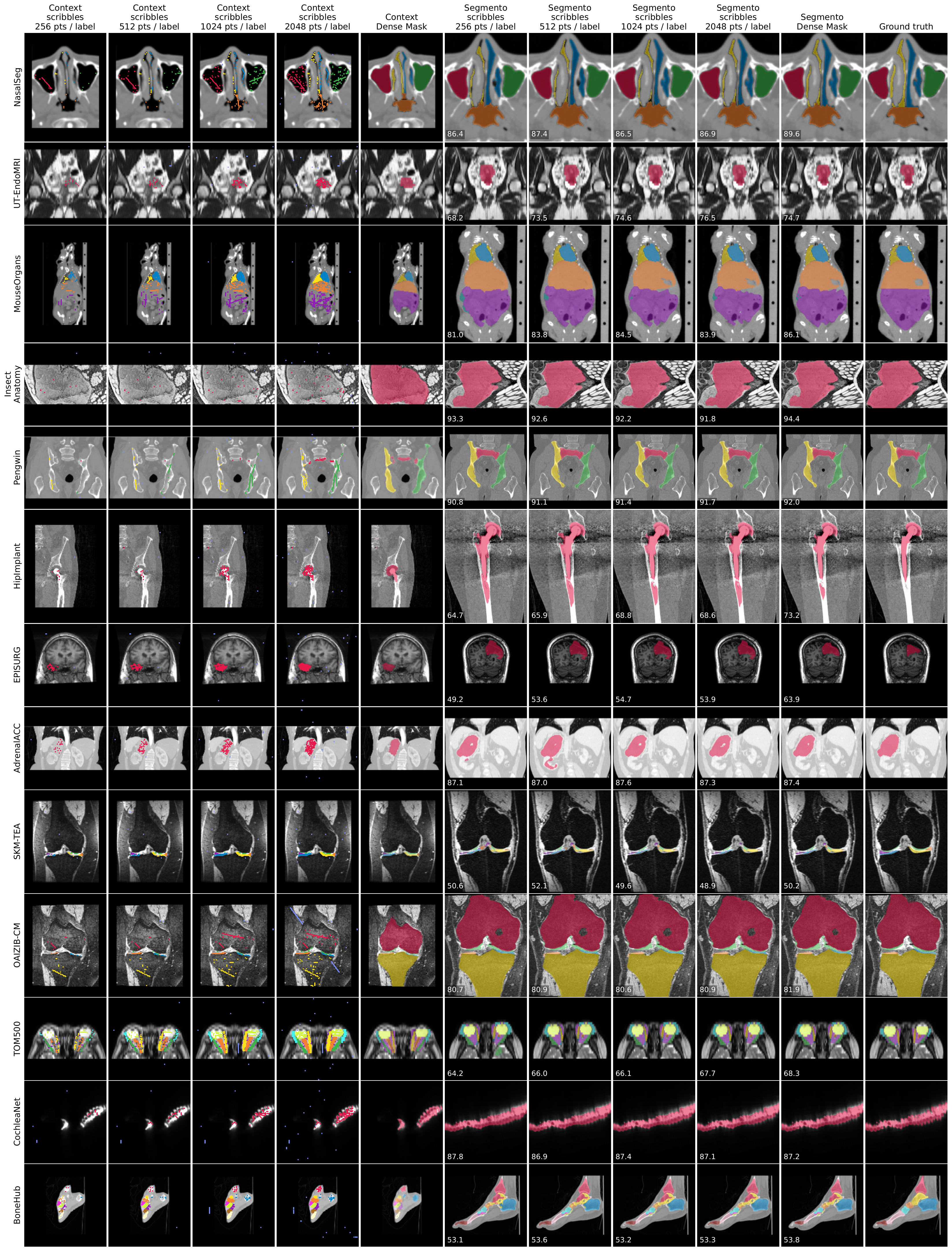}
    \caption{\textbf{Example predictions with different amounts of scribble annotations}. Predictions were made using a context set size of 8; we show one context example. We show predictions on one representative test example from each of the 13 unseen evaluation datasets. The \emph{dense mask} prediction uses all context points from the ground truth context set masks.}
    \label{fig:example_predictions_scribbles}
\end{figure*}

\subpara{Additional examples}
\cref{fig:example_predictions_scribbles} shows more examples of scribble annotations and the resulting predictions with varying numbers of context points from scribble annotations.  For small foreground labels, annotating $2{,}048$ voxels may make up a significant portion of the label. Thus, scribble annotations are more convenient for large labels.

\subsection{Warm-starting interactive segmentation tools}
\label{appendix:interactive_in_context}

\subpara{Fine-tuning nnInteractive}
We fine-tuned nnInteractive~\cite{isensee2025nninteractive} on our training data using predictions from \method with context size 4 and correction clicks as input. During training, we randomly simulate 1 to 5 rounds of interactive segmentation with 1 correction click per round sampled from the error region. To prepare the inputs for nnInteractive, we resample Segmento's in-context prediction to native resolution and then take a $192^3$ crop centered on the latest click, following how the model is used at inference time. 

We use a hybrid Dice and cross-entropy loss with equal weights. We perform gradient accumulation across interactive segmentation rounds such that we take one gradient step per training example. We optimize the loss using AdamW with a weight decay of 0.01 and a learning rate schedule with a linear warm-up over two epochs to $10^{-5}$ and then cosine annealing to zero over 50 epochs.

\begin{figure*}
    \centering
    \includegraphics[width=\linewidth]{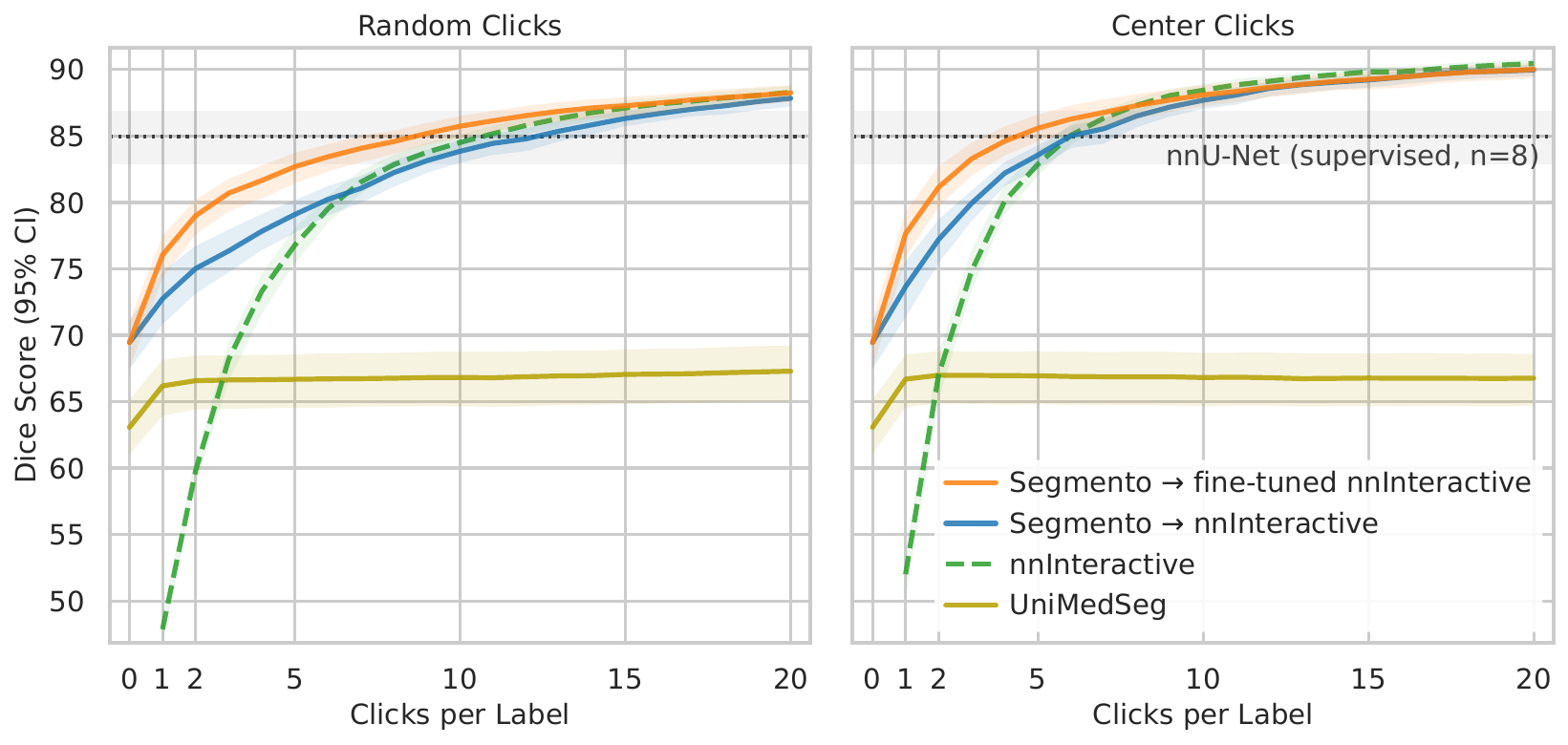}
    \caption{\textbf{Comparing results with random and center correction clicks}. The relative performance of the methods is similar across click types. Fine-tuning nnInteractive improved Dice more on random correction clicks, which match the fine-tuning conditions.}
    \label{fig:interactive_in_context_click_types}
\end{figure*}

\subpara{Additional results}
\cref{fig:interactive_in_context_click_types} compares results with center correction clicks (as in \cref{fig:dice_vs_clicks} in the main paper) to results using random correction clicks. While random correction clicks produce less accurate segmentations, the relative performance of the different approaches on average across datasets remains the same.

\begin{figure*}
    \centering
    \includegraphics[width=\linewidth]{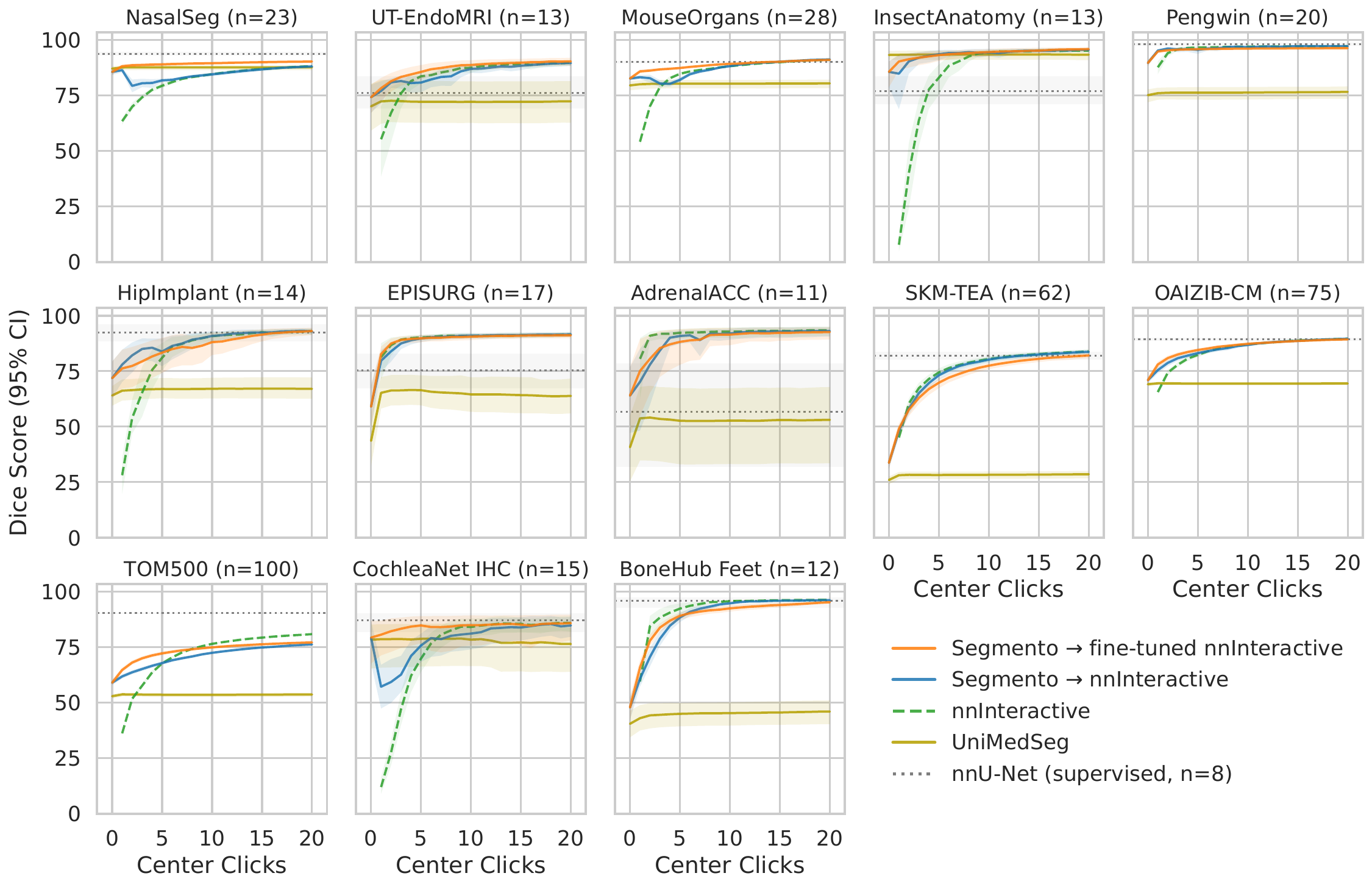}
    \caption{
    \textbf{Segmento can warm-start interactive segmentation tools.} We show results by dataset with context size 8, using 1 correction click in the center of the largest error region component in each round. 
    }
    \label{fig:interactive_in_context_center_clicks_per_dataset}
\end{figure*}

\cref{fig:interactive_in_context_center_clicks_per_dataset} shows results by dataset using center correction clicks. The warm-start from \method is most helpful on NasalSeg, UT-EndoMRI, MouseOrgans, InsectAnatomy, HipImplant, TOM500, and CochleaNet. With correction clicks, fine-tuned nnInteractive with the \method warm-start was able to achieve predictions with average Dice similar to fully-supervised models on 10 out of 13 datasets.

\begin{figure*}
    \centering
    \includegraphics[width=\linewidth]{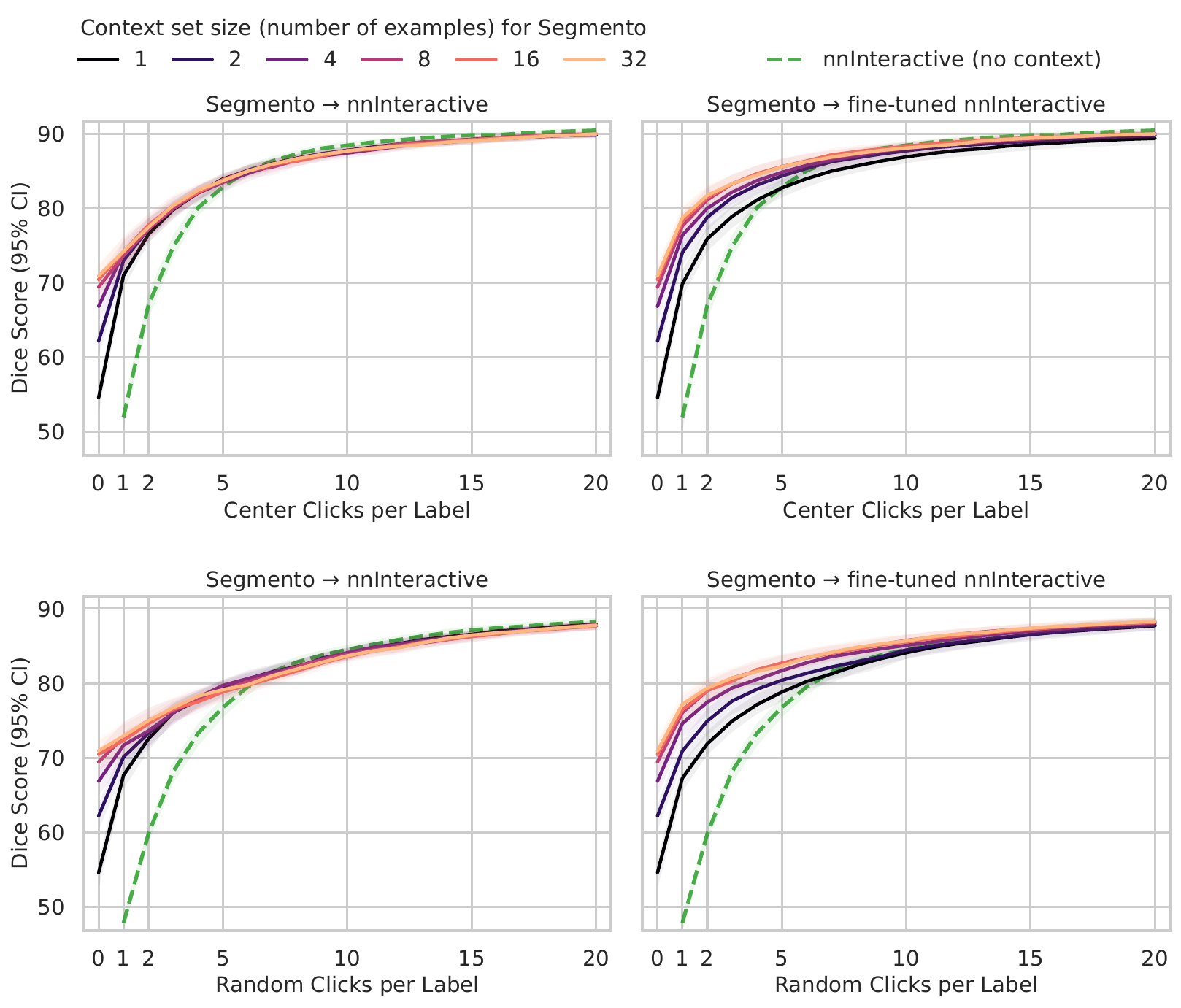}
    \caption{
    \textbf{Fine-tuning nnInteractive improves the benefits from the \method warm-start}, especially for random clicks and larger context set sizes. For each context set size, we make a multi-label in-context prediction with \method and then simulate random or center correction clicks to correct each label independently. 
    }
    \label{fig:interactive_in_various_context_sizes}
\end{figure*}

\cref{fig:interactive_in_various_context_sizes} shows how fine-tuning nnInteractive changes its performance with \method warm-starts using different context set sizes. Fine-tuned nnInteractive is better at using clicks to improve the quality of \method's predictions, particularly for larger context set sizes and random correction clicks. 

\begin{figure*}
    \centering
    \includegraphics[height=8.5in]{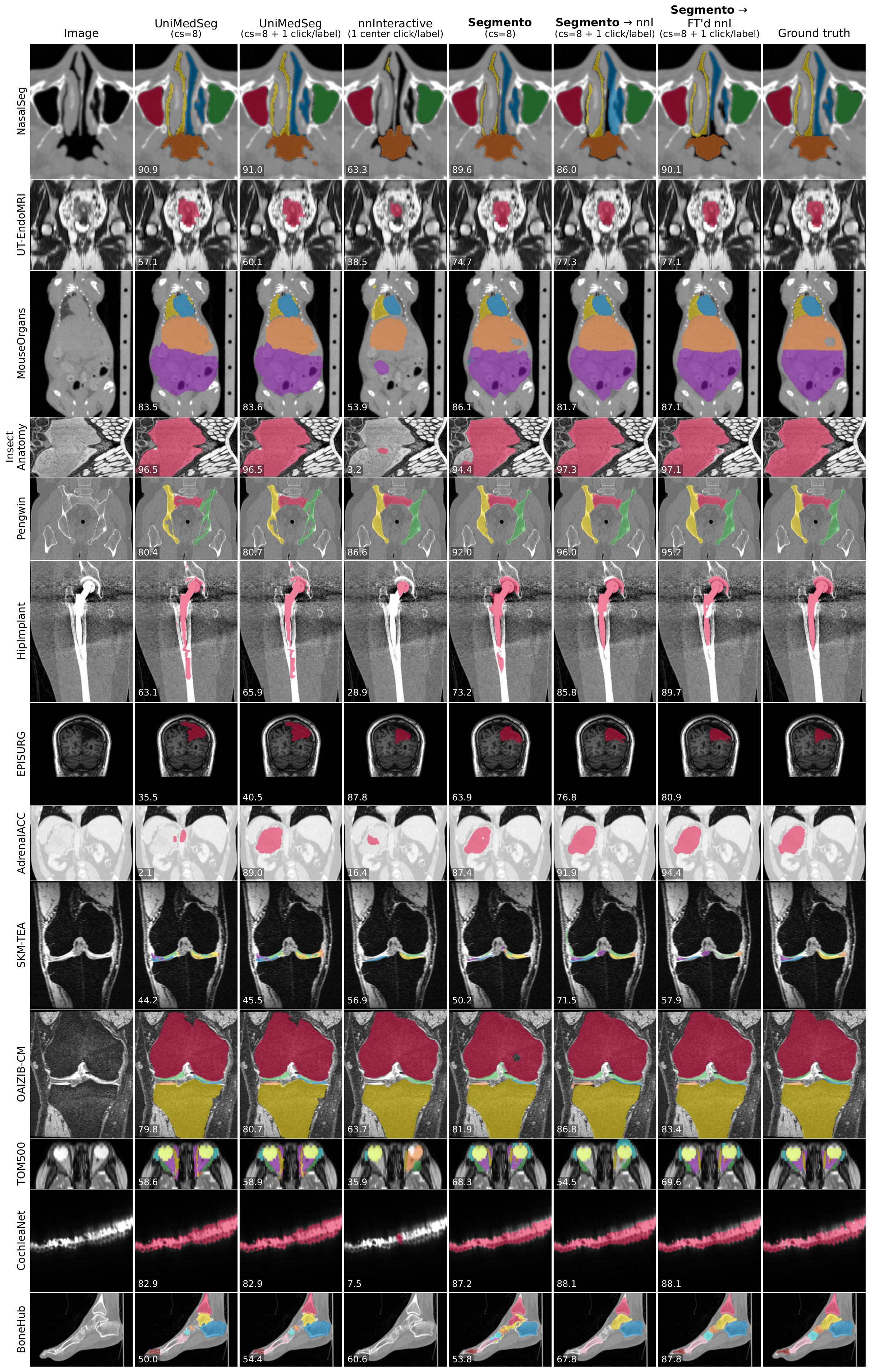}
    \caption{
    \textbf{Example predictions with context and correction clicks}. 
    We show predictions for one representative test example from each unseen evaluation dataset. For in-context methods, we show results with a context size of 8. For \method, we use all context points available. We visualize the context sets in \cref{fig:context_grid}. 
    }
    \label{fig:example_predictions_interactive}
\end{figure*}

\subpara{Additional examples}
\cref{fig:example_predictions_interactive} shows more test example predictions using \method to warm-start nnInteractive and fine-tuned nnInteractive.

\subsection{Ablations}
\label{appendix:ablations}

\subpara{Training strategies}
\cref{tab:training_ablation_dice_context_size} shows extended results from \cref{tab:incontext_training_ablation_dice} using different context sizes. Adding multi-label training and doubling the embedding dimension improve Dice on most context set sizes. The model trained with a variable context set produced higher Dice predictions than the fixed context set size model for context size 1, but was worse for larger context set sizes. 

\begin{table*}
    \centering
    \caption{\textbf{Evaluation of training strategies across context sizes.} We show results on the validation split of 10 unseen datasets. We report mean Dice over all datasets with standard error from bootstrapping over scans. Each model was evaluated with $2{,}048$ context points total per label. The second-to-last row is the final \method model. 
    }
    \label{tab:training_ablation_dice_context_size}
    \resizebox{\textwidth}{!}{%
    \begin{tabular}{ccccc|ccccc}
        \toprule
        \multicolumn{5}{c|}{Training} & \multicolumn{5}{c}{In-Context Dice at context size} \\
        \cmidrule(r){1-5} \cmidrule(l){6-10}
        \begin{tabular}{@{}c@{}}Multi-\\label\end{tabular} & \begin{tabular}{@{}c@{}}Real\\data\end{tabular} & \begin{tabular}{@{}c@{}}Synth.\\data\end{tabular} & \begin{tabular}{@{}c@{}}Embed.\\dim.\end{tabular} & \begin{tabular}{@{}c@{}}Context\\size\end{tabular} & $1$ & $2$ & $4$ & $8$ & $16$ \\
        \midrule
         & \checkmark & \checkmark & 64 & $4$ & \cellcolor[HTML]{BADE28}$52.8 \pm 0.9$ & \cellcolor[HTML]{1E9C89}$60.4 \pm 1.1$ & \cellcolor[HTML]{2A778E}\textcolor{white}{$63.7 \pm 1.1$} & \cellcolor[HTML]{33638D}\textcolor{white}{$65.5 \pm 1.0$} & \cellcolor[HTML]{38588C}\textcolor{white}{$66.4 \pm 1.1$} \\  
        \checkmark & \checkmark & \checkmark & 64 & $4$ & \cellcolor[HTML]{FDE725}$50.6 \pm 1.0$ & \cellcolor[HTML]{1F9A8A}\textcolor{white}{$60.5 \pm 1.1$} & \cellcolor[HTML]{355F8D}\textcolor{white}{$65.8 \pm 1.0$} & \cellcolor[HTML]{443B84}\textcolor{white}{$68.5 \pm 0.9$} & \cellcolor[HTML]{472C7A}\textcolor{white}{$69.6 \pm 0.9$} \\  
        \checkmark & \checkmark &  & 128 & $4$ & \cellcolor[HTML]{73D056}$55.2 \pm 1.1$ & \cellcolor[HTML]{228D8D}\textcolor{white}{$61.7 \pm 1.1$} & \cellcolor[HTML]{31678E}\textcolor{white}{$65.1 \pm 1.0$} & \cellcolor[HTML]{3C508B}\textcolor{white}{$67.0 \pm 0.9$} & \cellcolor[HTML]{404588}\textcolor{white}{$67.9 \pm 1.0$} \\  
        \checkmark & \checkmark & \checkmark & 128 & $4$ & \cellcolor[HTML]{4AC16D}$56.8 \pm 1.1$ & \cellcolor[HTML]{355F8D}\textcolor{white}{$\mathbf{65.8 \pm 1.3}$} & \cellcolor[HTML]{482878}\textcolor{white}{$\mathbf{69.9 \pm 1.1}$} & \cellcolor[HTML]{46075A}\textcolor{white}{$\mathbf{71.9 \pm 1.0}$} & \cellcolor[HTML]{440154}\textcolor{white}{$\mathbf{72.3 \pm 1.1}$} \\  
        \checkmark & \checkmark & \checkmark & 128 & $[1,4]$ & \cellcolor[HTML]{34B679}$\mathbf{57.9 \pm 1.2}$ & \cellcolor[HTML]{31688E}\textcolor{white}{$65.1 \pm 1.2$} & \cellcolor[HTML]{404588}\textcolor{white}{$67.8 \pm 1.2$} & \cellcolor[HTML]{482979}\textcolor{white}{$69.8 \pm 1.1$} & \cellcolor[HTML]{482576}\textcolor{white}{$70.0 \pm 1.2$} \\  
        \bottomrule
    \end{tabular}
    }
\end{table*}

\begin{figure*}
    \centering
    \includegraphics[width=\linewidth]{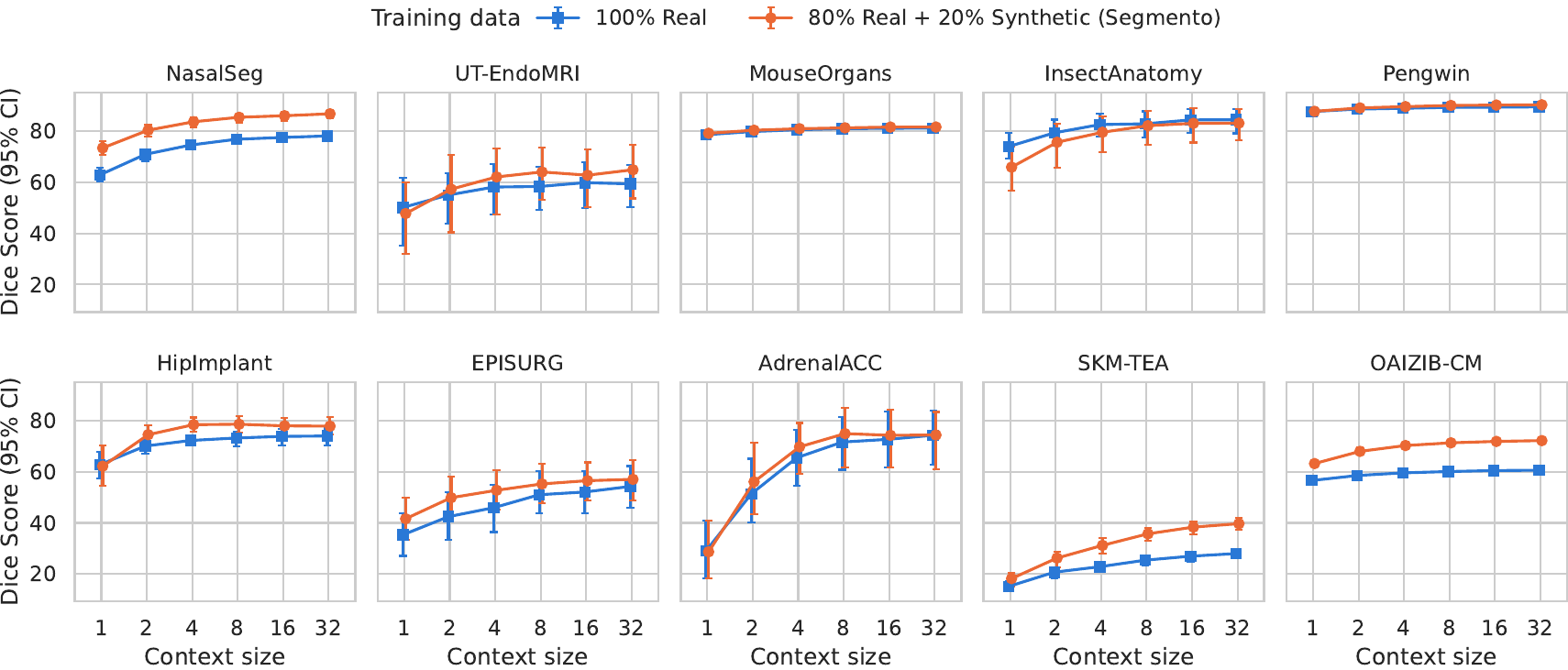}
    \caption{\textbf{Synthetic data ablation results by dataset}. We show results on the validation split of 10 datasets. We used a total of $2{,}048$ context points per label for all context set sizes.
    }
    \label{fig:ablation_data_per_dataset}
\end{figure*}

\subpara{Synthetic training data}
\cref{fig:ablation_data_per_dataset} shows the effect of ablating synthetic training data by individual dataset and across multiple context set sizes. Synthetic training data was most helpful on nasal cavity segmentation in NasalSeg, and on segmenting knee structures in SKM-TEA and OAIZIB-CM.

\clearpage
\begingroup
\makeatletter
\if@twocolumn
\onecolumn
\let\restoretrainingcolumns\twocolumn
\else
\let\restoretrainingcolumns\relax
\fi
\makeatother
\footnotesize
\setlength{\tabcolsep}{3pt}
\setlength{\LTcapwidth}{\textwidth}
\renewcommand{\arraystretch}{0.99}
\begin{longtable}{
  >{\raggedright\arraybackslash}p{\dimexpr0.27\textwidth-2\tabcolsep\relax}
  >{\raggedright\arraybackslash}p{\dimexpr0.135\textwidth-2\tabcolsep\relax}
  >{\raggedright\arraybackslash}p{\dimexpr0.22\textwidth-2\tabcolsep\relax}
  >{\raggedright\arraybackslash}p{\dimexpr0.265\textwidth-2\tabcolsep\relax}
  r
  r}
\caption{\textbf{Training datasets.} 
\emph{Labels} count foreground label classes. \emph{Scans} count unique subject/modality pairs across all splits. CADS labels are full-body anatomical masks of bones, organs, and muscles~\cite{xu2026cads}. FreeSurfer labels delineate brain anatomy~\cite{fischl2012freesurfer}.
}\label{tab:train_datasets}\\
\toprule
\textbf{Dataset} & \textbf{Modality} & \textbf{Description} & \textbf{Segmentation Targets} & \textbf{Labels} & \textbf{Scans} \\
\midrule
\endfirsthead
\caption[]{\textbf{Training datasets} (continued).}\\
\toprule
\textbf{Dataset} & \textbf{Modality} & \textbf{Description} & \textbf{Segmentation Targets} & \textbf{Labels} & \textbf{Scans} \\
\midrule
\endhead
\midrule
\multicolumn{6}{r}{Continued on next page}\\
\endfoot
\bottomrule
\endlastfoot
\rowcolor{gray!15}
Abdomen\allowbreak{}CT-1k (CADS)~\cite{AbdomenCT_1k} & CT & Abdomen & CADS segmentations & 87 & 1,062 \\
Abdomen\allowbreak{}CT-1k (FLARE 2021)~\cite{AbdomenCT_1k} & CT & Abdomen & Liver, spleen, kidneys, and pancreas & 4 & 361 \\
\rowcolor{gray!15}
ABIDE~\cite{ABIDE} & MR-T1 & Brain, with and without autism & FreeSurfer segmentations & 42 & 939 \\
ACDC~\cite{ACDC} & Cine MRI & Heart & Ventricles and myocardium & 3 & 100 \\
\rowcolor{gray!15}
ADHD200~\cite{ADHD200} & MR-T1 & Brain, children and adolescents with and without ADHD & FreeSurfer segmentations & 41 & 599 \\
ADNI~\cite{ADNI} & MR-T1 & Brain, longitudinal & FreeSurfer segmentations across aging, mild cognitive impairment, and Alzheimer's disease & 44 & 8,259 \\
\rowcolor{gray!15}
Aero\allowbreak{}Path~\cite{AeroPath1,AeroPath2} & CT & Chest & Lungs, trachea, and bronchi & 2 & 27 \\
AMOS~\cite{AMOS} & CT, MRI & Abdomen & Organs, vessels, and CADS segmentations & 130 & 360 \\
\rowcolor{gray!15}
APIS~\cite{APIS} & ADC & Brain & Ischemic stroke lesions & 1 & 60 \\
ARC~\cite{ARC1,ARC2} & FLAIR, MR-T2 & Brain & Chronic stroke lesions & 1 & 367 \\
\rowcolor{gray!15}
ATLAS~\cite{ATLAS} & MR-T1 & Brain & Stroke lesions & 1 & 655 \\
ATM~\cite{ATM1,ATM2,ATM3,ATM4,ATM5} & CT & Chest & Trachea and bronchi & 1 & 329 \\
\rowcolor{gray!15}
Atria\allowbreak{}Seg~\cite{AtriaSeg} & LGE-CMR & Heart & Left atrial cavity & 1 & 100 \\
auto\allowbreak{}PET~\cite{autoPET} & PET & Whole body & Tumors & 1 & 1,278 \\
\rowcolor{gray!15}
BBBC024~\cite{BBBC024} & Synthetic microscopy & HL60 cells & Cell nuclei & 1 & 240 \\
Beijing Paired 3T 7T~\cite{Beijing_Paired_3T_7T} & MR-T2 SPACE & Brain & Hippocampal subfields & 8 & 20 \\
\rowcolor{gray!15}
BHSD~\cite{BHSD} & CT & Head & Five types of intracranial hemorrhage & 5 & 192 \\
BOBs~\cite{BOBs} & MR-T1, MR-T2 & Brain, infants, longitudinal & Anatomical structures and tissue types & 35 & 102 \\
\rowcolor{gray!15}
BONBID HIE~\cite{BONBID_HIE} & ADC, ZADC & Brain, newborns & Hypoxic--ischemic injury & 1 & 170 \\
Brain\allowbreak{}CT 1mm~\cite{xu2026cads} & CT & Head & CADS segmentations & 44 & 484 \\
\rowcolor{gray!15}
Brain\allowbreak{}Development~\cite{BrainDevelopment1,BrainDevelopment2,BrainDevelopment3,BrainDevelopment5,BrainDevelopment6} & MR-T1 & Brain & Cortical and subcortical region masks from the Hammers atlases & 95 & 30 \\
Brain\allowbreak{}Met\allowbreak{}Share~\cite{BrainMetShare} & BRAVO, MR-T1c, FLAIR, MR-T1 & Brain & Metastases & 1 & 420 \\
\rowcolor{gray!15}
Bra\allowbreak{}TS (2023 GLI)~\cite{BraTS_2023_GLI_1,BraTS_2023_GLI_2,BraTS_2023_GLI_3} & MR-T1c, FLAIR, MR-T1, MR-T2 & Brain, glioma, before resection & Enhancing tumor, necrotic core, and FLAIR hyperintensity & 3 & 5,328 \\
Bra\allowbreak{}TS (2023 MEN)~\cite{BraTS_2023_MEN} & MR-T1c, FLAIR, MR-T1, MR-T2 & Brain, meningioma, before surgery & Enhancing tumor, nonenhancing core, and FLAIR hyperintensity & 3 & 4,320 \\
\rowcolor{gray!15}
Bra\allowbreak{}TS (2023 MET NYU)~\cite{BraTS_2023_MET} & MR-T1c, FLAIR & Brain, metastases & Enhancing tumor, nonenhancing core, and FLAIR hyperintensity & 3 & 328 \\
Bra\allowbreak{}TS (2023 MET)~\cite{BraTS_2023_MET} & MR-T1c, FLAIR, MR-T1, MR-T2 & Brain, metastases & Enhancing tumor, nonenhancing core, and FLAIR hyperintensity & 3 & 1,072 \\
\rowcolor{gray!15}
Bra\allowbreak{}TS (2023 PED)~\cite{BraTS_2023_PED} & MR-T1c, FLAIR, MR-T1, MR-T2 & Brain, pediatric cohort & Enhancing tumor, nonenhancing component, and edema & 3 & 576 \\
Bra\allowbreak{}TS (2023 SSA)~\cite{BraTS_2023_SSA} & MR-T1c, FLAIR, MR-T2 & Brain, glioma, before resection & Enhancing tumor, necrotic core, and FLAIR hyperintensity & 3 & 225 \\
\rowcolor{gray!15}
Bra\allowbreak{}TS (2024 GLI)~\cite{BraTS_2024_GLI} & MR-T1c, FLAIR, MR-T1, MR-T2 & Brain, glioma, longitudinal follow-up after treatment & Enhancing tissue, necrotic core, and FLAIR hyperintensity & 3 & 2,452 \\
Bra\allowbreak{}TS (2024 MEN RT)~\cite{BraTS_2024_MEN_RT} & MR-T1c & Brain, meningioma, radiotherapy planning & Gross tumor volume & 1 & 500 \\
\rowcolor{gray!15}
Bra\allowbreak{}TS (2024 PED)~\cite{BraTS_2024_PED} & MR-T1c, FLAIR, MR-T1, MR-T2 & Brain, pediatric cohort & Enhancing tumor, nonenhancing tumor, edema, and cysts & 4 & 1,044 \\
Breast\allowbreak{}DCEDL~\cite{BreastDCEDL} & DCE-MRI & Breast & Tumors & 1 & 161 \\
\rowcolor{gray!15}
Breast\allowbreak{}Divider (AMBL)~\cite{BreastDivider} & MR-T1c, MR-T1, MR-T2 & Breast & Left and right breasts & 2 & 1,896 \\
Breast\allowbreak{}Divider (Duke)~\cite{BreastDivider,BreastDivider_Duke} & MR-T1c, MRI, MR-T1 & Breast & Left and right breasts and lesions & 3 & 2,252 \\
\rowcolor{gray!15}
Breast\allowbreak{}Divider (EA1141)~\cite{BreastDivider,BreastDivider_EA1141} & MRI & Breast & Left and right breasts & 2 & 491 \\
Breast\allowbreak{}Divider (ISPY1)~\cite{BreastDivider,BreastDivider_ISPY1} & MR-T1c & Breast & Left and right breasts and lesions & 3 & 4 \\
\rowcolor{gray!15}
Breast\allowbreak{}Divider (ISPY2)~\cite{BreastDivider,BreastDivider_ISPY2} & MR-T1c, MR-T1 & Breast & Left and right breasts and lesions & 3 & 344 \\
Breast\allowbreak{}Divider (ODELIA)~\cite{BreastDivider,BreastDivider_ODELIA} & MR-T1c, MR-T1, MR-T2 & Breast & Left and right breasts & 2 & 600 \\
\rowcolor{gray!15}
BTCPreop~\cite{BTCPreop1,BTCPreop2} & MR-T1 & Brain, tumor, before resection & Gliomas and meningiomas & 1 & 36 \\
BTCV (Abdomen)~\cite{BTCV} & CT & Abdomen & Organs, vessels, and CADS segmentations & 124 & 50 \\
\rowcolor{gray!15}
BTCV (Cervix)~\cite{BTCV} & CT & Pelvis, cervical cancer & Bladder, rectum, bowel, and uterus & 4 & 30 \\
CAD PE~\cite{gonzalez2020computer} & CT & Chest, pulmonary embolism assessment & CADS segmentations & 111 & 40 \\
\rowcolor{gray!15}
CC tumor heterogeneity~\cite{CC_tumor_heterogeneity} & MR-T2 & Pelvis, longitudinal during radiotherapy & Cervical tumors & 1 & 23 \\
c\allowbreak{}DEMRIS~\cite{cDERMIS} & LGE-CMR & Heart, atrial fibrillation, before and after radiofrequency catheter ablation & Left atrial endocardium & 1 & 30 \\
\rowcolor{gray!15}
Cere\allowbreak{}Vess\allowbreak{}MRA~\cite{CereVessMRA1,CereVessMRA2} & MRA & Brain & Cerebral arteries & 1 & 271 \\
CETUS~\cite{CETUS} & Ultrasound & Heart & Left ventricle over a cardiac cycle & 1 & 45 \\
\rowcolor{gray!15}
CHAOS~\cite{CHAOS_1,CHAOS_2,CHAOS_3} & CT, MR-T1, MR-T2 & Abdomen & Organs and CADS segmentations & 69 & 80 \\
COBRE~\cite{COBRE_1,COBRE_2} & MR-T1 & Brain, with and without schizophrenia & FreeSurfer segmentations & 41 & 129 \\
\rowcolor{gray!15}
COSTA~\cite{COSTA} & MRA & Brain & Intracranial vessels & 1 & 170 \\
CPTAC CCRCC~\cite{CPTAC_CCRCC_dataset} & CT & Chest and abdomen, clear-cell renal carcinoma & CADS segmentations & 72 & 258 \\
\rowcolor{gray!15}
CPTAC LUAD~\cite{CPTAC_LUAD_dataset} & CT & Chest and abdomen, lung adenocarcinoma & CADS segmentations & 95 & 133 \\
Cross\allowbreak{}Mo\allowbreak{}DA~\cite{CrossMoDA_1,CrossMoDA_2} & MR-T1c & Head & Vestibular schwannoma and cochlea & 1 & 210 \\
\rowcolor{gray!15}
CT Images In COVID 19~\cite{harmon2020artificial} & CT & Chest, COVID-19, longitudinal & CADS segmentations & 104 & 121 \\
CT Lymph Nodes~\cite{roth2014new} & CT & Chest and abdomen, lymph node assessment & CADS segmentations & 87 & 174 \\
\rowcolor{gray!15}
CT ORG~\cite{rister2020ct} & CT & Multiple regions & CADS segmentations & 76 & 140 \\
CT RATE~\cite{hamamci2024developing} & CT & Chest & CADS segmentations & 95 & 3,134 \\
\rowcolor{gray!15}
CT TRI~\cite{xu2026cads} & CT & Abdomen & CADS segmentations & 70 & 193 \\
CURVAS~\cite{CURVAS_3} & CT & Abdomen & Kidneys, liver, and pancreas & 3 & 25 \\
\rowcolor{gray!15}
DAPAtlas~\cite{DAPAtlas_1,isensee_nnunet_2021,autoPET} & CT & Whole body & Organs, vessels, muscles, and bones & 107 & 482 \\
Duke\allowbreak{}Liver~\cite{DukeLiver} & MR-T1 & Abdomen & Liver & 1 & 105 \\
\rowcolor{gray!15}
Emidec~\cite{Emidec} & LGE-CMR & Heart & Left ventricular cavity, myocardium, infarct, and no-reflow regions & 4 & 100 \\
Ex vivo Cortex 7T~\cite{zeng2024segmentation} & MRI & Cerebral cortex & Vessels & 1 & 10 \\
\rowcolor{gray!15}
Ex vivo Synthetic~\cite{chollet2024neurovascularsegmentationsoctdeep} & Synthetic MRI & Brain & Vessels & 1 & 916 \\
Extracerebral (ICBM)~\cite{Extracerebral_ICBM} & MR-PD, MR-T1, MR-T2 & Brain templates & Whole-brain, gray matter, white matter, and cerebrospinal fluid masks & 4 & 18 \\
\rowcolor{gray!15}
Extracerebral (MMFP)~\cite{Extracerebral_MMFP} & MR-T1 & Brain & FreeSurfer segmentations & 38 & 16 \\
Fe\allowbreak{}TA~\cite{FeTA} & MR-T2 & Brain, fetuses & Brain tissues, ventricles, and cerebellum & 7 & 80 \\
\rowcolor{gray!15}
Fluo C3DH A549~\cite{Flu_C3DH_A549} & Microscopy & Cell culture, time series & Human A549 lung cancer cells & 1 & 2 \\
FOMO~\cite{BraTS_2023_GLI_1,BraTS_2023_MEN,BraTS_2023_MET,BraTS_2023_PED,FOMO25_1,FOMO25_10,FOMO25_11,FOMO25_12,FOMO25_3,FOMO25_8,OASIS,simpson2019large} & FLAIR & Brain & Meningiomas & 1 & 23 \\
\rowcolor{gray!15}
GSP~\cite{GSP} & MR-T1 & Brain, young adults & FreeSurfer segmentations & 44 & 3,530 \\
Ha\allowbreak{}N-Seg~\cite{HaN_Seg} & CT & Head and neck & Brainstem, spinal cord, salivary glands, optic nerves, and CADS segmentations & 106 & 42 \\
\rowcolor{gray!15}
HVSMR~\cite{HVSMR} & Cine MRI & Heart & Four heart chambers and four great vessels & 8 & 60 \\
I2CVB~\cite{I2CVB} & MR-T2 & Pelvis & Whole prostate & 1 & 19 \\
\rowcolor{gray!15}
Infant Multimodal Brainstem~\cite{magnain2024dandi000874} & MRI & Ex vivo brainstem & Vessels & 1 & 5 \\
INSTANCE~\cite{INSTANCE_1,INSTANCE_2} & CT & Head & Intracranial hemorrhage & 1 & 100 \\
\rowcolor{gray!15}
ISBI Prostate~\cite{bloch2015nci} & MR-T2 & Pelvis & Prostate central gland and peripheral zone & 2 & 30 \\
ISLES (2017)~\cite{ISLES_2017} & ADC, MTT, TTP, Tmax & Brain & Ischemic stroke lesions & 1 & 172 \\
\rowcolor{gray!15}
ISLES (2022)~\cite{ISLES_2022_1,ISLES_2022_2} & ADC & Brain & Ischemic stroke lesions & 1 & 250 \\
Ki\allowbreak{}PA~\cite{KiPA_1,KiPA_2,KiPA_3,KiPA_4} & CT & Abdomen & Kidney, renal tumor, renal artery, and renal vein & 4 & 70 \\
\rowcolor{gray!15}
Ki\allowbreak{}TS (2019)~\cite{KiTS_2,heller2021state} & CT & Abdomen & Kidney and tumor & 2 & 210 \\
Ki\allowbreak{}TS (2021)~\cite{heller2021state} & CT & Abdomen, renal tumors & CADS segmentations & 72 & 300 \\
\rowcolor{gray!15}
Ki\allowbreak{}TS (2023)~\cite{KiTS_3} & CT & Abdomen & Kidney, tumor, and cyst & 3 & 489 \\
Learn2Reg~\cite{hering2022learn2reg} & CT & Abdomen & CADS segmentations & 63 & 16 \\
\rowcolor{gray!15}
Leg3DUS~\cite{duque2024ultrasound} & Ultrasound & Lower extremity & Gastrocnemius and soleus muscles & 3 & 34 \\
LGGFlair~\cite{LGGFlair} & FLAIR, MR-T1 & Brain & FLAIR abnormalities in lower-grade glioma & 1 & 220 \\
\rowcolor{gray!15}
LI HCCSeg~\cite{LI_HCCSeg} & MR-T1 & Abdomen & Liver and hepatocellular carcinoma & 2 & 17 \\
LIDC IDRI~\cite{armato2011lung} & CT & Chest, lung nodule assessment & CADS segmentations & 137 & 997 \\
\rowcolor{gray!15}
Li\allowbreak{}TS~\cite{LiTS} & CT & Abdomen & Liver, lesions, and CADS segmentations & 74 & 201 \\
LUNA~\cite{LUNA_1,LUNA_2} & CT & Chest, lung nodule detection & Left lung, right lung, and trachea & 3 & 888 \\
\rowcolor{gray!15}
M CRIB~\cite{alexander_2019} & MR-T1 & Brain, newborns & Cortical and subcortical anatomy & 89 & 10 \\
MAMA MIA~\cite{M_CRIB_1,M_CRIB_2} & DCE-MRI & Breast, cancer & Tumors & 1 & 6,473 \\
\rowcolor{gray!15}
MCIC~\cite{MCIC} & MR-T1 & Brain, schizophrenia & FreeSurfer segmentations & 41 & 195 \\
MDPA Cerny~\cite{MDPA_Cerny} & MR-T1 & Brain & Pituitary adenoma, pituitary gland, carotids, and optic pathway & 5 & 50 \\
\rowcolor{gray!15}
Media\allowbreak{}Struct~\cite{MediaStruct_1,MediaStruct_2} & CT & Chest & Mediastinal organs, vessels, and lymph nodes & 15 & 15 \\
MSBaghdad~\cite{MSBaghdad} & FLAIR, MR-T1, MR-T2 & Brain & Multiple sclerosis lesions & 1 & 180 \\
\rowcolor{gray!15}
MSD (Brain\allowbreak{}Tumour)~\cite{antonelli2022medical,simpson2019large} & MR-T1c, FLAIR, MR-T1, MR-T2 & Brain & Enhancing tumor, nonenhancing tumor, and edema & 3 & 1,936 \\
MSD (Colon)~\cite{antonelli2022medical,simpson2019large} & CT & Abdomen & Primary colon tumors & 1 & 126 \\
\rowcolor{gray!15}
MSD (Heart)~\cite{antonelli2022medical,simpson2019large} & MRI & Heart & Left atrium & 1 & 20 \\
MSD (Hepatic\allowbreak{}Vessel)~\cite{antonelli2022medical,simpson2019large} & CT & Abdomen & Hepatic vessels and tumors & 2 & 303 \\
\rowcolor{gray!15}
MSD (Hippocampus)~\cite{antonelli2022medical,simpson2019large} & MRI & Brain & Anterior and posterior hippocampus & 2 & 260 \\
MSD (Liver)~\cite{antonelli2022medical,simpson2019large} & CT & Abdomen & Liver and tumors & 2 & 131 \\
\rowcolor{gray!15}
MSD (Lung)~\cite{antonelli2022medical,simpson2019large} & CT & Chest & Lung tumors & 1 & 63 \\
MSD (Pancreas)~\cite{antonelli2022medical,simpson2019large} & CT & Abdomen & Pancreas and tumors & 2 & 281 \\
\rowcolor{gray!15}
MSD (Prostate)~\cite{antonelli2022medical,simpson2019large} & ADC, MR-T2 & Pelvis & Peripheral and transition zones of the prostate & 2 & 64 \\
MSD (Spleen)~\cite{antonelli2022medical,simpson2019large} & CT & Abdomen & Spleen & 1 & 41 \\
\rowcolor{gray!15}
MSLes\allowbreak{}Seg~\cite{MSLesSeg_1} & FLAIR, MR-T1, MR-T2 & Brain, longitudinal & Multiple sclerosis lesions & 1 & 159 \\
MSSEG~\cite{MSSEG_1,MSSEG_2} & FLAIR & Brain & Multiple sclerosis lesions & 1 & 40 \\
\rowcolor{gray!15}
NLST~\cite{national2011reduced} & CT & Chest, longitudinal lung cancer screening & CADS segmentations & 97 & 7,172 \\
NSCLC Radiogenomics~\cite{bakr2018radiogenomic} & CT & Chest, non-small-cell lung cancer & CADS segmentations & 110 & 131 \\
\rowcolor{gray!15}
Nuc\allowbreak{}MM~\cite{NucMM} & Microscopy & Zebrafish brain & Nuclei & 1 & 1 \\
OASIS~\cite{OASIS, OASIS_neurite} & MR-T1 & Brain & Anatomical regions and tissue compartments & 38 & 414 \\
\rowcolor{gray!15}
Open MS Data (cross-sectional)~\cite{Open_MS_Data} & MR-T1c, FLAIR, MR-T1, MR-T2 & Brain, cross-sectional & Brain tissue and multiple sclerosis lesions & 2 & 120 \\
Open MS Data (longitudinal)~\cite{Open_MS_Data} & FLAIR & Brain, longitudinal & Brain tissue and multiple sclerosis lesions & 2 & 20 \\
\rowcolor{gray!15}
Open\allowbreak{}Neuro ds004199~\cite{ds004199:1.0.6} & FLAIR & Brain & Focal cortical dysplasia lesions in epilepsy & 1 & 141 \\
Pancreas CT~\cite{roth2015deeporgan} & CT & Abdomen & CADS segmentations & 64 & 80 \\
\rowcolor{gray!15}
Pancreatic CT CBCT Seg~\cite{han2021deep} & CT & Abdomen, pancreatic cancer, radiotherapy & CADS segmentations & 30 & 93 \\
Pediatric CT SEG~\cite{Pediatric_CT_SEG} & CT & Chest, abdomen, and pelvis, children & Organs, bones, and body outline & 30 & 359 \\
\rowcolor{gray!15}
Pedi\allowbreak{}MS~\cite{PediMS} & FLAIR, MR-T1 & Brain, children, longitudinal & Brain tissue and multiple sclerosis lesions & 2 & 18 \\
PHE SICH CT IDS~\cite{PHE_SICH_CT_IDS} & CT & Head & Edema around intracerebral hemorrhage & 1 & 120 \\
\rowcolor{gray!15}
PROMISE12~\cite{I2CVB} & MR-T2 & Pelvis & Whole prostate across imaging sites & 1 & 37 \\
Re\allowbreak{}MIND~\cite{ReMIND_1} & FLAIR, MR-T1 & Brain, tumor, before and during resection & Cerebrum, ventricles, whole tumor, residual tumor, and surgical target & 5 & 135 \\
\rowcolor{gray!15}
Rib\allowbreak{}Frac~\cite{ribfracchallenge2025} & CT & Chest, rib fracture detection & CADS segmentations & 126 & 660 \\
RIDER Lung CT~\cite{zhao2009evaluating} & CT & Chest, lung cancer, longitudinal & CADS segmentations & 84 & 59 \\
\rowcolor{gray!15}
SAROS~\cite{koitka2024saros} & CT & Whole body & CADS segmentations & 129 & 900 \\
Seg\allowbreak{}A~\cite{SegA} & CTA & Chest and abdomen & Aorta and major branches & 1 & 56 \\
\rowcolor{gray!15}
Seg\allowbreak{}CQ500~\cite{Seg_CQ} & CT & Head & Intracranial hemorrhage & 1 & 51 \\
Seg\allowbreak{}THOR~\cite{SegTHOR} & CT & Chest & Aorta, heart, esophagus, and trachea & 4 & 40 \\
\rowcolor{gray!15}
Seg\allowbreak{}Thy~\cite{SegThy} & MR-T1 & Neck & Thyroid, carotid arteries, and jugular veins & 5 & 28 \\
Shifts\allowbreak{}Challenge (2022 Part1 MSSEG)~\cite{ShiftsChallenge_1} & MR-T1c, MR-T1, MR-T2 & Brain & Multiple sclerosis lesions & 1 & 15 \\
\rowcolor{gray!15}
Shifts\allowbreak{}Challenge (2022 Part2 Best)~\cite{ShiftsChallenge} & FLAIR, MR-PD, MR-T1, MR-T2 & Brain & Multiple sclerosis lesions & 1 & 48 \\
Shifts\allowbreak{}Challenge (2022 Part2 Ljubljana)~\cite{ShiftsChallenge} & MR-T1c, FLAIR, MR-T1, MR-T2 & Brain & Multiple sclerosis lesions & 1 & 96 \\
\rowcolor{gray!15}
Sib\allowbreak{}BMS~\cite{SibMS} & MR-T1c, FLAIR, MR-T1, MR-T2 & Brain & Multiple sclerosis lesions & 2 & 391 \\
SLIVER~\cite{SLIVER} & CT & Abdomen & Liver & 1 & 20 \\
\rowcolor{gray!15}
SOOP~\cite{SOOP} & DWI & Brain & Acute ischemic stroke lesions & 1 & 1,455 \\
SPIDER~\cite{SPIDER} & MR-T1, MR-T2, MR-T2 SPACE & Lumbar spine & Vertebrae, discs, and spinal canal & 19 & 447 \\
\rowcolor{gray!15}
Spine Mets CT Seg~\cite{Spine_Mets_CT_Seg_1,Spine_Mets_CT_Seg_2} & CT & Spine, metastatic disease & Thoracic and lumbar vertebrae & 17 & 55 \\
Spine\allowbreak{}Web (Dataset15)~\cite{SpineWeb_Alex} & CT & Spine & Vertebrae & 19 & 10 \\
\rowcolor{gray!15}
Spine\allowbreak{}Web (Dataset7)~\cite{SpineWeb_Dataset7} & MR-T2 & Spine & Intervertebral discs & 1 & 15 \\
STOIC~\cite{revel2021study} & CT & Chest, COVID-19 & CADS segmentations & 110 & 2,000 \\
\rowcolor{gray!15}
TCGA KICH~\cite{TCGA_KICH_dataset} & CT & Chest and abdomen, chromophobe renal carcinoma & CADS segmentations & 119 & 17 \\
TCGA KIRC~\cite{TCGA_KIRC_dataset} & CT & Chest and abdomen, clear-cell renal carcinoma & CADS segmentations & 109 & 398 \\
\rowcolor{gray!15}
TCGA KIRP~\cite{TCGA_KIRP_dataset} & CT & Chest and abdomen, papillary renal carcinoma & CADS segmentations & 78 & 19 \\
TCGA LIHC~\cite{TCGA_LIHC_dataset} & CT & Chest and abdomen, hepatocellular carcinoma & CADS segmentations & 90 & 242 \\
\rowcolor{gray!15}
TDSC~\cite{TDSC} & Ultrasound & Breast & Tumors & 1 & 130 \\
Tooth\allowbreak{}Fairy~\cite{ToothFairy} & CBCT & Mandible & Inferior alveolar canal & 1 & 138 \\
\rowcolor{gray!15}
Top\allowbreak{}Brain~\cite{ToPCoW,TopBrain_3} & CT, MRA & Brain & Cerebral arteries and veins & 31 & 50 \\
Top\allowbreak{}Co\allowbreak{}W~\cite{ToPCoW} & CT, MRA & Brain & Arteries of the circle of Willis & 9 & 260 \\
\rowcolor{gray!15}
Total\allowbreak{}Segmentator (MRI v1)~\cite{TotalSegmentator_MR_v1} & MRI & Whole body & Organs, muscles, vessels, and bones & 56 & 268 \\
Total\allowbreak{}Segmentator (v1)~\cite{wasserthal2023totalsegmentator} & CT & Whole body & CADS segmentations & 18 & 1,203 \\
\rowcolor{gray!15}
UCSF BMSR~\cite{UCSF_BMSR} & MR-T1c, FLAIR, Subtraction MRI, Synthetic MR-T2, MR-T1 & Brain & Metastases & 1 & 1,570 \\
Ultra\allowbreak{}Cortex~\cite{UltraCortex} & MR-T1 & Brain & Cortical gray matter and cerebral white matter & 4 & 12 \\
\rowcolor{gray!15}
Uter\allowbreak{}US~\cite{UterUS} & Ultrasound & Pelvis & Uterus & 1 & 311 \\
Valdo~\cite{Valdo_1,Valdo_2,Valdo_3,Valdo_4} & FLAIR, MR-T1, MR-T2 & Brain & Enlarged perivascular spaces & 1 & 18 \\
\rowcolor{gray!15}
Ver\allowbreak{}Se (2019)~\cite{VerSe} & CT & Spine & Individual cervical, thoracic, and lumbar vertebrae & 25 & 104 \\
Ver\allowbreak{}Se (2020)~\cite{VerSe} & CT & Spine & Individual cervical, thoracic, and lumbar vertebrae & 26 & 141 \\
\rowcolor{gray!15}
Ver\allowbreak{}Se (CADS)~\cite{VerSe} & CT & Spine & CADS segmentations & 24 & 374 \\
VISCERAL (Gold Corpus)~\cite{jimenez2016visceral} & CT & Chest and abdomen & Torso anatomy and CADS segmentations & 133 & 40 \\
\rowcolor{gray!15}
VISCERAL (Silver Corpus)~\cite{krenn2016silver} & CT & Chest and abdomen & Torso anatomy and CADS segmentations & 103 & 127 \\
WMH~\cite{WMHChallenge} & FLAIR & Brain & White matter hyperintensities and a combined mask for lacunes, nonlacunar infarcts, and hemorrhages & 2 & 60 \\
\rowcolor{gray!15}
WORD~\cite{WORD_1,WORD_2} & CT & Abdomen & Organs and bowel & 16 & 120 \\
\end{longtable}
\clearpage
\restoretrainingcolumns
\endgroup

\end{document}